%% file: draft.tex
\documentclass[a4paper,12pt]{article}
\pdfoutput=1

\usepackage{jheppub}
\usepackage[utf8]{inputenc}
\usepackage{amsmath,amssymb,amsthm}
\usepackage{physics,mathtools}
\usepackage{float}
\usepackage{bbm}
\usepackage[style=base]{subcaption} 
\usepackage{empheq}
\usepackage{xcolor}
\usepackage{tikz}

\makeatletter
\def\@fpheader{\vspace{0.1mm}}
\makeatother
\newcommand{\bw}{\begin{widetext}}
\newcommand{\ew}{\end{widetext}}
\newcommand{\bea}{\begin{eqnarray}}
\newcommand{\eea}{\end{eqnarray}}
\newcommand{\be}{\begin{equation}}
\newcommand{\ee}{\end{equation}}
\newcommand{\bca}{\begin{cases}}
\newcommand{\eca}{\end{cases}}

\newcommand{\ben}{\begin{enumerate}}
\newcommand{\een}{\end{enumerate}}
\newcommand{\ii}{\mathrm{i}}

\def\ie{\begin{equation}\begin{aligned}}
\def\fe{\end{aligned}\end{equation}}

\makeatletter
\let\over\@@over
\makeatother

\usepackage{youngtab}

\def\mud{\tfrac{d}{2}-1}

\title{
    OPE data from large-charge correlators in the critical $O(N)$ model
}

\author{Jozef Csipes,  Elizabeth Helfenberger, Manuela Kulaxizi,\\ Andrei Parnachev}

\affiliation{
School of Mathematics and Hamilton Mathematics Institute, \\
Trinity College, Dublin 2,
Ireland
}

\emailAdd{csipesj@tcd.ie, helfenbe@tcd.ie, kulaxizm@tcd.ie, andrei.parnachev@tcd.ie}

\abstract{
    We study heavy-heavy-light-light (HHLL) correlation functions in the critical $O(N)$ vector model, in which the heavy operators carry parametrically large charge under the global $O(N)$ symmetry. We focus on the double-scaling limit of large charge $j$ and large $N$, with their ratio fixed. Using an asymptotic analysis of the correlator, we extract OPE data for $O(N)$ singlets exchanged in the light-light channel, obtaining leading-twist data in the lightcone limit and showing how it interpolates between small and large values of $j/N$. We also extract weighted sums of higher-twist OPE coefficients, obtaining a linear constraint on vacuum OPE coefficients which, when combined with existing results, allows us to determine a previously unknown vacuum OPE coefficient at large $N$. Mapping to the Lorentzian cylinder, we consider a shifted correlator in which light insertions are placed at nearly antipodal points. We subsequently take a modified Regge limit, in which the frequency, momentum, and a charge-dependent parameter are simultaneously taken to be large with their ratios fixed. In this limit, the momentum-space propagator reduces to a massless free propagator multiplied by a charge-dependent phase. In position space, it recovers the $N=\infty$ leading-twist Regge trajectories of the critical $O(N)$ model.

}

\begin{document}

\maketitle

\section{Introduction and summary}
A common strategy for probing nonperturbative physics in quantum field theory is to expand in a parametrically large dimensionless quantity. While familiar examples such as ’t Hooft’s large-$N$ expansion modify parameters of the theory, the more recently introduced large-charge expansion \cite{Hellerman:2015nra, Monin:2016jmo} introduces a hierarchy of scales through the choice of state. The large-charge expansion applies to conformal field theories (CFTs) with some global symmetry $G$. The idea is that a two-point function of operators with a large charge under $G$ can be written as a path integral dominated by a semiclassical saddle point which is distinct from the vacuum. This saddle describes, via the state-operator correspondence, the ground state of a fixed-charge sector of the underlying CFT, with some symmetry-breaking pattern $G \to H$ due to the presence of the charge. The hierarchy of energy scales makes the setup amenable to an effective field theory analysis, and dynamics are constrained by the precise symmetry-breaking pattern of the saddle. 

\bigskip

In the past decade, much progress has been made in developing the large-charge expansion. Many of the developments harness effective field theory to describe the behavior of fluctuations around the large-charge ground state for a variety of symmetry-breaking patterns and phases \cite{Alvarez-Gaume:2016vff, Cuomo:2017vzg, Hellerman:2017efx, Hellerman:2017sur, Loukas:2017lof, Banerjee:2017fcx, Badel:2019khk, Cuomo:2021ygt,Dondi:2022wli, Cuomo:2022kio,Cuomo:2024fuy}, or combine the large-charge expansion with other control parameters to extract conformal data in a double-scaling limit \cite{Bourget:2018obm, Badel:2019oxl, Alvarez-Gaume:2019biu, Giombi:2020enj, Giombi:2022gjj, Dondi:2021buw,  Dondi:2022zna, Caetano:2023zwe, Paul:2023rka}. A complementary approach is to study the large-charge expansion from the perspective of the conformal bootstrap. In this setting, several works have studied four-point functions involving two large-charge operators and two light operators, i.e. ``heavy-heavy-light-light'' (HHLL) correlation functions \cite{Jafferis:2017zna, Kiaee:2025jly, Kiaee:2026guk}. These bootstrap studies demonstrate how universal features of the large-charge expansion emerge from consistency conditions on the HHLL correlators. However, much of the focus has been on constraining the OPE data in the heavy-light exchange channels, while the light-light OPE channel remains considerably less understood.

\bigskip

While the heavy-light OPE channel of HHLL correlators encodes fluctuations above the large-charge ground state, the light-light channel determines the expectation values of local operators in the charged state through the heavy-heavy-light OPE coefficients $\lambda_{HHL}$. As discussed in \cite{Jafferis:2017zna}, the existence of a thermodynamic limit places constraints on the large-charge scaling of these coefficients. It is therefore of interest to observe how this behavior emerges from an explicit microscopic calculation. 

\bigskip

The light-light OPE channel decomposition is difficult in a generic bootstrap setting due to the presence of unknown neutral operators \cite{Jafferis:2017zna}, but it becomes tractable in certain theories where there is an additional control parameter and independently known light-light OPE data. For example, recent calculations of HHLL correlators in $\mathcal{N} = 4$ SYM in the double-scaling limit of large charge and $g_{YM}^2\to 0$ have extracted heavy-heavy-light OPE coefficients involving the Konishi operator \cite{Brown:2024yvt, Brown:2025cbz}. It is natural to ask whether one can also extract this data in theories without supersymmetry. In this work, we address this question in the critical $O(N)$ model and investigate how the microscopic OPE data reorganize in the thermodynamic limit.

\bigskip

Our focus is on HHLL correlators in the critical $O(N)$ vector model in $2<d<4$. We work in the double-scaling limit of large charge $j$ and large-$N$, with $j/N$ held fixed. This precise setting was explored in \cite{Giombi:2020enj}, where HHLL correlators were computed directly from a microscopic Lagrangian using conformal ladder integrals. One of the main goals of this work is to extract conformal data in the light-light OPE channel of these correlators, and study how the heavy-heavy-light OPE coefficients interpolate between the regimes $j/N \ll 1$ and $j/N \gg 1$.\footnote{For related studies of the critical $O(N)$ model in heavy states and at finite temperature, see e.g. Refs.~\cite{Antipin:2020abu,Popov:2024aek,Sachdev:1993pr,Petkou:2018ynm,Diatlyk:2023msc,David:2024pir,Barrat:2025nvu}.} 

\bigskip

A further motivation for investigating HHLL correlators in the critical $O(N)$ model is to contrast with holographic CFTs\footnote{While the singlet sector of the critical $O(N)$ vector model is conjectured to be dual to Vasiliev higher-spin gravity~\cite{Vasiliev:1990en,Klebanov:2002ja,Vasiliev:2003ev}, the heavy charged states we consider are not in the singlet sector Hilbert space.}, where such correlators are frequently used as probes of black hole physics. In general, the Regge limit of holographic correlators describes high-energy scattering in the bulk \cite{Cornalba:2006xm,Cornalba:2007zb,Cornalba:2007fs,Costa:2012cb,Kulaxizi:2017ixa}. For momentum-space HHLL correlators, they acquire a phase shift in the Regge limit which depends on the impact parameter of trajectories in the bulk, the properties of which were studied in \cite{Kulaxizi:2018dxo,Kulaxizi:2019tkd,Parnachev:2020zbr, Aprile:2025hlt,Jia:2026pmv}. It has also been observed that, for CFTs with a large central charge and large gap in the higher-spin spectrum, the exchanged operators which dominate the light-light OPE channel in the Regge limit are given by multi-stress-tensor composites\footnote{Away from the Regge limit, double-trace operators also contribute in the light-light channel.} \cite{Kulaxizi:2019tkd, Karlsson:2019qfi,Karlsson:2019dbd,Karlsson:2019txu,Karlsson:2020ghx}. In this work, we investigate how this picture is modified when analyzing a model with a large central charge, but no large gap in the higher-spin spectrum -- the critical $O(N)$ model. Regge trajectories were recently studied in this model in \cite{Li:2025knf} using light-ray operators. 

\bigskip

The rest of this paper is organized as follows. In Sec. \ref{sec:flat-space}, we extract OPE data from a flat-space HHLL correlator derived in \cite{Giombi:2020enj}, which used the double-scaled limit of large charge $j$ and large $N$. We find it convenient to express results in terms of the parameter $c_\sigma$, which is defined as the one-point function coefficient of the Hubbard-Stratonovich auxiliary field $\sigma$ at the large-charge saddle,
\begin{equation}
\sigma_* (x; x_1, x_2) = c_\sigma \frac{|x_1-x_2 |^2}{|x_1 - x|^2 |x_2-x|^2}\,,
\end{equation}
where the heavy insertions are at points $x_1$ and $x_2$. The parameter $c_\sigma$ is a dimensionless function of $j/N$ determined by the saddle point equation. We first concentrate on the lowest-twist operators exchanged in the leading lightcone limit. The HHLL correlator takes the form of an integral, whose lightcone limit does not commute with performing the integral. To make progress, we use the method of regions, separating the domain of integration into two intervals and performing an asymptotic expansion in the external parameters. We extract heavy-heavy-light OPE data in the $O(N)$ singlet channel and observe in Eq. \ref{eq:ope-large-small-jhat} how the data interpolates between small and large $j/N$. 

\bigskip

In Sec. \ref{ssec:higher-twist}, we analyze higher-twist operators in the combined limit 
\begin{equation}
    u\to 0, \quad c_\sigma \to \infty, \quad u c_\sigma \text{ fixed} 
\end{equation}
where $u$ is a conformal cross-ratio and $u\to 0$ corresponds to the coincidence limit of light operators. We extract weighted OPE coefficients $b_n$ in Eq. \ref{eq:higher-twist-cb-coeffs} for twist-$2n$ operators. This corresponds to exchanges of composites of the auxiliary field $\sigma$, which take the schematic form $[\sigma^n]_{k,\ell}=  \sigma^{n-1} \partial^{2k}\partial_{\mu_1} \dots \partial_{\mu_\ell} \sigma $. The OPE coefficients of the multi-$\sigma$ composites with the heavy operators take a simple form at the large-charge saddle. This, combined with the weighted OPE coefficients $b_n$ we extract from the correlator, actually allows us to solve for vacuum OPE data $\lambda_{\phi\phi\sigma^n}$ for the first few values of $n$. However, for twist-6 operators and higher ($n\geq 3$), there is mixing between the multi-$\sigma$ composites which must be resolved. As we discuss in Sec. \ref{ssec:unmixing}, this resolution is possible for twist-6, using mixing coefficients computed in \cite{Derkachov:1997gc, Derkachov:1998js}. We are thus able to extract $\lambda_{\phi\phi\sigma^3}$ in Eq. \ref{eq:ope-double-twist}, which to our knowledge is a new piece of vacuum OPE data for the large-$N$ critical $O(N)$ model. 

\bigskip

In Sec. \ref{sec:finite-density}, we analyze the same correlator using a finite chemical potential approach as in \cite{Alvarez-Gaume:2019biu}. We find it convenient in this case to work on the cylinder, where the large-charge operators prepare the ground state of a fixed-charge sector. After establishing the equivalence with the flat-space result in Sec. \ref{sec:equivalence-to-flat-space}, we place the light operators at nearly antipodal points on the cylinder with Lorentzian time separation close to $\pi$ and proceed to take the Regge limit. In a holographic theory, the momentum-space representation of this shifted Regge correlator would typically take the form of a free propagator multiplied by a phase, encoding the deflection of a light probe propagating in the bulk geometry sourced by the heavy operator. In our case, taking the Regge limit, $\omega,k\to\infty$ with their ratio fixed, simply yields the massless free propagator. To retain the effects of the heavy state, we thus take a combined Regge and large-charge limit of the shifted correlator,
\begin{equation}
    \omega, k, c_\sigma \to \infty, \quad \frac{\omega}{k}, \frac{c_\sigma}{k} \text{ fixed}.
\end{equation}
In this limit, the free propagator acquires a nontrivial finite phase. We proceed to analyze the resulting correlator in position space and recover the leading-twist singlet-sector Regge trajectory and its shadow at infinite $N$.

\section{Flat space correlator}\label{sec:flat-space}
\subsection{Review of $O(N)$ model large-charge expansion}\label{ssec:review-flat-space}
We start by reviewing the construction of large $O(N)$-charge states in flat $d$-dimensional Euclidean space for $2<d<4$, as computed in \cite{Giombi:2020enj}. The basic idea is to compute the two-point function of composite operators with large $O(N)$-charge $j$ using a saddle point approximation in the double-scaling limit of large $j$, large $N$, and fixed $j/N$
\begin{equation}
    j, N\to \infty, \quad \hat{j} \equiv \frac{j}{N} \text{ fixed}.
\end{equation}
One can consider the following composite operator with $O(N)$ charge $j$ in the totally symmetric traceless representation
\begin{equation}
    O_j (u, x) \equiv (u_i \phi^i)^j.
\end{equation}
Here $u_i$ is a null auxiliary $N$-component vector to keep track of $O(N)$ indices. The two-point function of large charge operators is given by
\begin{equation}
\begin{split}
\langle O_j^\dagger (u_1, x_1) O_j (u_2, x_2) \rangle &= \int [\mathcal{D} \phi] [\mathcal{D} \sigma] (\bar{u}_1^i \phi_i (x_1))^j (u_2^k \phi_k (x_2))^j e^{- \int d^dx \left[ \frac{1}{2} (\partial_\mu \phi_i)(\partial^\mu \phi^i) + \frac{1}{2}\sigma \phi_i \phi^i \right] } \\
\end{split}
\end{equation}
Since the action is quadratic in $\phi$, we can rewrite the integrand as $j!$ Wick contractions of the $\phi$ fields after interchanging $\mathcal{D} \phi$ and $\mathcal{D}\sigma$. One can introduce the Green's function (note that $\sigma$ can have nontrivial spatial dependence)
\begin{equation}
   (-\partial^2+\sigma) G(x, y ; \sigma) = \delta^{(d)}(x-y)
\end{equation}
and the two-point function becomes
\begin{equation}
\begin{split}
\langle O^\dagger_j (u_1, x_1) O_j (u_2, x_2) \rangle &= j! (\bar{u}_{1,i} u_{2,k} \delta_{ik})^j   \int [\mathcal{D} \sigma] G(x_1, x_2; \sigma )^j  e^{-\frac{N}{2}\log \det (-\partial^2 + \sigma)}  \\
&= j! (\bar{u}_1 \cdot u_2 )^j \int [\mathcal{D} \sigma] e^{-N \left(\frac{1}{2}\log\det (-\partial^2 + \sigma) - \hat{j}\log G(x_1, x_2; \sigma) \right)}
\end{split}
\end{equation}
Because of the double-scaling limit, there is a new semiclassical saddle point when we extremize the effective action with respect to $\sigma$:
\begin{equation}
\frac{\delta}{\delta \sigma} \left(\frac{1}{2}\log\det (-\partial^2 + \sigma) - \hat{j} \log G(x_1, x_2; \sigma) \right) = 0.
\end{equation}
The two-point function of the large charge operators at the saddle point is just
\begin{equation}
\begin{split}
\langle O^\dagger_j (u_1, x_1) O_j (u_2, x_2) \rangle &\approx  j! (\bar{u}_1 \cdot u_2 )^j e^{-N \left(\frac{1}{2}\log\det (-\partial^2 + \sigma_*) - \hat{j} \log G(x_1, x_2; \sigma_*) \right)} \\
&\equiv \frac{j! (\bar{u}_1 \cdot u_2 )^j \mathcal{N}^j}{|x_{12}|^{2\Delta_j}}, \qquad \mathcal{N} = \frac{C_\phi (\frac{d}{2}-1)}{\sqrt{(\frac{d}{2}-1)^2+c_\sigma}}.
\end{split}
\end{equation}
The coefficient $C_\phi$ above is the normalization of the $O(N)$ fundamental scalars: 
\begin{equation}\label{eq:phi-normalization}
    C_\phi = \frac{1}{(d-2)\text{Vol}(S^{d-1})}.
\end{equation}
In the rest of the text, we take $x_1$ and $x_2$ to be special points: the locations of the large charge insertions. The large charge operators $O_j$ have conformal dimension given by \cite{Hellerman:2015nra,Giombi:2020enj}
\begin{equation}\label{eq:deltaj}
\begin{split}
\Delta_j &= \begin{cases} 
N\left[ (\frac{d}{2}-1)\hat{j} -\frac{2^{d-3}d \sin(\frac{\pi d}{2}) \Gamma(\frac{d-1}{2})}{\pi^{3/2}\Gamma(\frac{d}{2}+1)}\hat{j}^2 + \dots \right], & \hat{j} \ll 1 \\
N \left[ \left(1-\frac{1}{d}\right) \left(-\frac{2^d \sin \left(\frac{\pi  d}{2}\right) \Gamma \left(\frac{d}{2}+1\right) \Gamma
   \left(\frac{d}{2}\right)}{\pi d}\right)^{\frac{1}{d-1}} \hat{j}^{\frac{d}{d-1}} + \dots \right],  & \hat{j} \gg 1 
\end{cases}
\end{split}
\end{equation}
The leading order functional dependence of $\Delta_j$ on $j$ in the large-charge regime can be obtained by dimensional analysis and requiring energy and charge density to remain finite in the large volume limit. More explicitly, after mapping to the cylinder $\mathbb{R}\times S^{d-1} $ we have, by the state-operator correspondence,
\begin{equation}\label{eq:energy-charge-density}
\begin{split}
\text{Energy density } &\equiv \mathcal{E} = \frac{\Delta_j}{R^d}  \\
\text{Charge density } &\equiv q = \frac{j}{R^{d-1}} \\
\end{split}
\end{equation}
Then the requirement that $\mathcal{E}$ and $q$ are nonvanishing as $R\to \infty$ implies that $\mathcal{E}^{1/d} \sim q^{\tfrac{1}{d-1}}$ and thus $\Delta_j \sim j^{\frac{d}{d-1}}$. 
The $O(N)$ model in particular has $\Delta_j \sim N  \hat{j}^{\frac{d}{d-1}}$. The saddle point solution $\sigma = \sigma_*$ was found in \cite{Giombi:2020enj} to be
\begin{equation} \label{eq:sigma-saddle}
\sigma_* (x; x_1, x_2) = c_\sigma \frac{|x_1-x_2 |^2}{|x_1 - x|^2 |x_2-x|^2}
\end{equation}
where $c_\sigma$ is a function of $\hat{j}$ and is obtained by solving the saddle point equation for a given $\hat{j}$. 
The relationship between $\hat{j}$ and $c_\sigma$ at the saddle point interpolates between two behaviors:
\begin{equation}\label{eq:jhat-to-csig}
\hat{j} =  \begin{cases}
c_\sigma  \frac{\pi ^{5/2} 2^{-d} \csc ^2\left(\frac{\pi  d}{2}\right)}{\Gamma \left(2-\frac{d}{2}\right) \Gamma \left(\frac{d-1}{2}\right)}+ O(c_\sigma^2),  & c_\sigma \ll 1 \\
c_\sigma^{(d-1)/2} \left[\frac{2^{-d} d \Gamma \left(-\frac{d}{2}\right)}{\Gamma \left(\frac{d}{2}\right)} - \frac{1}{c_\sigma} \frac{\pi  2^{-d} (d-1) \csc \left(\frac{\pi  d}{2}\right)}{3 \Gamma \left(\frac{d}{2}-1\right)^2}  +  O(\tfrac{1}{c_\sigma^2}) \right], & c_\sigma \gg 1 
\end{cases}
\end{equation}
In terms of $c_\sigma$ as a function of $\hat{j}$, we have
\begin{equation}\label{eq:csig-of-jhat}\hspace{-2cm}
c_\sigma =  \begin{cases}
\frac{2^d \sin ^2\left(\frac{\pi  d}{2}\right) \Gamma \left(2-\frac{d}{2}\right) \Gamma \left(\frac{d-1}{2}\right)}{\pi ^{5/2}} \hat{j} + O(\hat{j}^2),   & \hat{j} \ll 1 \\
\left(\frac{2^d \Gamma \left(\frac{d}{2}\right)}{d \Gamma \left(-\frac{d}{2}\right)}\right)^{\frac{2}{d-1}} \hat{j}^{\frac{2}{d-1}} -\frac{1}{12} (d-2)^2 + O( \hat{j}^{-\frac{2}{d-1}} )  , & \hat{j} \gg 1 
\end{cases}
\end{equation}
\subsection{Light-light channel OPE decomposition}
We would like to understand the OPE decomposition in the light-light (LL) channel of the following heavy-heavy-light-light correlation function. We consider unit-normalized operators with charge $j$ under the global $O(N)$ symmetry, with null auxiliary vectors given by $u^i = (1, i, 0, \dots, 0)$. The operators are defined as
\begin{equation}\label{eq:Z-normalization}
\begin{split}
\mathcal{Z}^j  &= \frac{(\phi_1 + i \phi_2)^j}{\sqrt{2^j j! \mathcal{N}^j}}, \qquad \bar{\mathcal{Z}}^j = \frac{(\phi_1 - i \phi_2)^j}{\sqrt{2^j j! \mathcal{N}^j}}. 
\end{split}
\end{equation}
The four-point function can be written in terms of conformal cross-ratios
\begin{equation}\label{eq:HHLL}
    \begin{split}
        \langle \mathcal{Z}^j (x_1)   \bar{\mathcal{Z}}^j (x_2) \phi_k (x_3) \phi_l (x_4) \rangle = \frac{f_{kl}(u,v)}{|x_{12}|^{2\Delta_j}|x_{34}|^{d-2}} 
    \end{split}
\end{equation}
with $u$ and $v$ defined as
\begin{equation}\label{eq:crossratios}
        u = \frac{x_{12}^2 x_{34}^2}{x_{13}^2 x_{24}^2}, \qquad v = \frac{x_{14}^2 x_{23}^2}{x_{13}^2 x_{24}^2}.
\end{equation}
In order to identify exchanged operators, one needs to decompose the $\phi_k \times \phi_l$ and $\bar{\mathcal{Z}}^j \times \mathcal{Z}^j$ OPEs into $O(N)$ irreps. The allowed $O(N)$ representations of exchanged operators are given by 
\begin{equation}
    ([j] \otimes [j]) \cap ([1]\otimes [1]) = [0] \oplus[2]\oplus [1,1] 
\end{equation}
meaning they decompose into the singlet (S), traceless symmetric (T) and antisymmetric (A) representations. We define the following projectors\footnote{Their normalizations are (note the implied summation over duplicate indices)
\begin{equation}
\begin{split}
P_S^{ij;kl} P_S^{kl ;mn} &= N P_{S}^{ij;mn}  \\
P_{T}^{ij;kl} P_{T}^{kl;mn} &= P_{T}^{ij ;mn} \\
P_{A}^{ij;kl} P_{A}^{kl ;mn} &= P_{A}^{ij;mn} .
\end{split}
\end{equation}}:
\begin{equation}\label{eq:projectors}
\begin{split}
\text{Singlet: } P_S^{ij;kl} &=  \delta^{ij}\delta^{kl} \\
\text{Traceless symmetric: } P_{T}^{ij;kl} &= \frac{1}{2} \left(\delta^{ik} \delta^{jl} + \delta^{il}\delta^{jk} - \frac{2}{N} \delta^{ij}\delta^{kl} \right)  \\
\text{Antisymmetric: } P_{A}^{ij;kl} &= \frac{1}{2} \left(\delta^{ik}\delta^{jl}-\delta^{il}\delta^{jk}\right) 
\end{split}
\end{equation}
Let us denote $f_S (u,v)$ as the function of cross-ratios corresponding to the projection of \ref{eq:HHLL} onto $O(N)$-singlet exchanges
\begin{equation}\label{eq:HHLL-singlet}
    \begin{split}
        &\frac{1}{N}\delta^{kl}\langle \mathcal{Z}^j (x_1)   \bar{\mathcal{Z}}^j (x_2) \phi_k (x_3) \phi_l (x_4) \rangle  = \frac{f_S (u,v)}{|x_{12}|^{2\Delta_j}|x_{34}|^{d-2}}  \\
        &= \frac{1}{N}\bigg[\langle \mathcal{Z}^j (x_1)   \bar{\mathcal{Z}}^j (x_2) \phi_1 (x_3) \phi_1 (x_4) \rangle+\langle \mathcal{Z}^j (x_1)   \bar{\mathcal{Z}}^j (x_2) \phi_2 (x_3) \phi_2 (x_4) \rangle \\
        &+(N-2)\langle \mathcal{Z}^j (x_1)   \bar{\mathcal{Z}}^j (x_2) \phi_3 (x_3) \phi_3 (x_4) \rangle \bigg]\\
    \end{split}
\end{equation}
The correlators above were computed in \cite{Giombi:2020enj} using a combination of large-$N$ Wick contractions and conformal ladder integral technology. For unit-normalized operators, they are given at leading order in the double scaling limit of large $j$ and $N$ by 
\begin{equation}
    \begin{split} \label{eq:4-pt-correlator-general}
        &\langle \mathcal{Z}^j (x_1)   \bar{\mathcal{Z}}^j (x_2) \phi_k (x_3) \phi_k (x_4) \rangle \\
        &= \frac{1}{|x_{12}|^{2\Delta_j}|x_{34}|^{d-2}}\begin{cases}
            \frac{\frac{d}{2}-1}{2 \alpha}j \left(\frac{u}{\sqrt{v}}\right)^{d/2-1}(v^{\alpha/2}+v^{-\alpha/2})+F(u,v) & k = 1,2 \\
            F(u,v) & k\geq 3
        \end{cases}
    \end{split}
\end{equation}
Here we have denoted 
\begin{equation}\label{eq:alpha-definition}
    \alpha = \sqrt{\left(\frac{d}{2}-1\right)^2+c_\sigma}
\end{equation}
with $c_\sigma$ the coefficient of the $\sigma$ one-point function as defined in the previous section, and
\begin{equation}\label{eq:F-before-COV}
\begin{split}
F(u, v) &\equiv  1- u^{d/2-1} \frac{\sqrt{c_\sigma}}{2} \int_0^\infty dk \frac{\left(2k+\log (v)\right)  J_1\left(\sqrt{c_{\sigma } k (k+\log (v)) }\right)}{\sqrt{k (k+\log (v))} \left(u +e^{-k}-1 + v (e^k-1)\right)^{\frac{d}{2}-1}}.
\end{split}
\end{equation}
Plugging this into Eq. \ref{eq:HHLL-singlet} and discarding terms that are suppressed in the double-scaling limit, we have
\begin{equation}\label{eq:singlet-flat-space}
    \begin{split}
        f_S (u,v) &= F(u,v) + F^\text{ch}(u,v)
    \end{split}
\end{equation}
where $F^\text{ch}(u,v)$ is the additional contribution that comes from the $\phi_1$ and $\phi_2$ fields, which combine into the charged fields $\sim \phi_1\pm i\phi_2$. $F^\text{ch}(u,v)$ is explicitly given by
\begin{equation}\label{eq:F-ch}
\begin{split}
        \frac{F^\text{ch}(u,v)}{|x_{12}|^{2\Delta_j}|x_{34}|^{d-2}} &=\frac{2}{N}\left(\langle \mathcal{Z}^j (x_1)   \bar{\mathcal{Z}}^j (x_2) \phi_1 (x_3) \phi_1 (x_4) \rangle - \langle \mathcal{Z}^j (x_1)   \bar{\mathcal{Z}}^j (x_2) \phi_3 (x_3) \phi_3 (x_4) \rangle \right) \\
        F^\text{ch}(u,v)&=\frac{(\frac{d}{2}-1)}{\alpha}\hat{j}\left(\frac{u}{\sqrt{v}}\right)^{d/2-1}(v^{\alpha/2}+v^{-\alpha/2}).
\end{split}
\end{equation}
To analyze the lightcone limit of $f_S (u,v)$, one needs to take $u\to 0$ with fixed $v$. To this end, we first simplify the form of $F(u,v)$ using the change of variables
\begin{equation}\label{eq:change-of-vars}
w = \sqrt{k (k+\log (v)) }\,,
\end{equation}
which gives\footnote{For $v<1$, the map is two-to-one in the range $0<k<-\log(v)$. In this case, one must include the contribution to $F(u,v)$ given by
\begin{equation} \label{eq:vanishing-integral}
    \begin{split}
    &\int_0^{-\log(v)}dk  \frac{\left(2k+\log (v)\right)  J_1\left(\sqrt{c_{\sigma } k (k+\log (v)) }\right)}{\sqrt{k (k+\log (v))} \left(u +e^{-k}-1 + v (e^k-1)\right)^{\frac{d}{2}-1}} .
    \end{split}
\end{equation}
However, this vanishes due to the antisymmetry of the integrand about $k = -\log(v)/2$.}
\begin{equation}\label{eq:FuvCOV}
\begin{split}
F(u,v) 
 &=  1- u^{d/2-1}\sqrt{c_\sigma}  \int_0^\infty dw \ \frac{J_1(\sqrt{c_\sigma} w)}{ \left[2 \sqrt{v} \cosh\left(\frac{1}{2}\sqrt{4 w^2+ \log(v)^2} \right)+u -v-1\right]^{\frac{d}{2}-1}}. 
\end{split}
\end{equation}
The limit $u\to 0$ of Eq. \ref{eq:FuvCOV} does not commute with performing the integral, but we can use the method of regions to perform an asymptotic expansion. 
\subsubsection{Asymptotic expansion of correlator}
Expanding the denominator of the integrand $D(w)$ in small $w$, we see that
\begin{equation}
    D(w) = u + \frac{(v-1)}{\log(v)} w^2 + O(w^4).
\end{equation}
This tells us that $u$ can only be factored outside the denominator when $w \gg \sqrt{ u \log(v)/(v-1)}$. We introduce a scale $\delta$ such that
\begin{equation}
   \sqrt{\frac{u \log(v)}{v-1}} \ll \delta \ll 1
\end{equation}
Then we separate the integral into two pieces $\int_0^\infty dw =\int_0^\delta dw + \int_\delta^\infty dw$, defining
\begin{equation}
    \begin{split}
        &F(u,v) = 1 \\
        &- u^{d/2-1} \sqrt{c_\sigma} \left(\int_0^\delta dw + \int_\delta^\infty dw \right)\frac{J_1(\sqrt{c_\sigma} w)}{ \left[2 \sqrt{v} \cosh\left(\frac{1}{2}\sqrt{4 w^2+ \log(v)^2} \right)+u -v-1\right]^{\frac{d}{2}-1}} \\
        &\equiv 1- (I_1 (u,v)+I_2(u,v)).
    \end{split}
\end{equation}
The first piece at small $u$ is given by
\begin{equation}\label{eq:I1-definition}
    \begin{split}
        I_1(u,v) &\approx u^{d/2-1}\sqrt{c_\sigma} \int_0^\delta dw \ \frac{J_1(\sqrt{c_\sigma} w)}{ \left[u + \frac{(v-1)}{ \log(v)} w^2\right]^{\frac{d}{2}-1}} = \sqrt{c_\sigma a}\int_0^{\delta/\sqrt{a}} dw \frac{J_1(\sqrt{c_\sigma a} w)}{(1+w^2)^{d/2-1}} . 
    \end{split}
\end{equation}
Here we have denoted
\begin{equation}
   a \equiv \frac{u \log(v)}{v-1} .
\end{equation}
The second piece at small $u$ is given by 
\begin{equation}\label{eq:I2-definition}
    \begin{split}
        I_2 (u,v) &= u^{d/2-1} \sqrt{c_\sigma}\int_\delta^\infty dw \frac{J_1(\sqrt{c_\sigma} w)}{ \left[2 \sqrt{v} \cosh\left(\frac{1}{2}\sqrt{4 w^2+ \log(v)^2} \right) -v-1\right]^{\frac{d}{2}-1}} + O(u^{d/2}) 
    \end{split}
\end{equation}
The small-$u$ limit can only be evaluated in certain regimes where the parameter $\hat{j}$ is very small or very large. Because $\hat{j}$ is an increasing function of $c_\sigma$, as seen in Eq. \ref{eq:jhat-to-csig}, we refer to the ``small (large) $\hat{j}$ limit'' and ``small (large) $c_\sigma$ limit'' interchangeably. 

\bigskip

\textbf{Small $\hat{j}$ limit}
\bigskip

When $c_\sigma$ is small, so that
\begin{equation}
    \delta \sqrt{c_\sigma} \ll 1,
\end{equation}
we can approximate $I_1 (u,v)$ as  
\begin{equation}\label{eq:small-cs-asymptotic}
    \begin{split}
        I_1(u,v) &\underset{\delta \sqrt{c_\sigma}\ll 1}{\simeq} \frac{c_\sigma a}{2}\int_0^{\delta / \sqrt{a}} dw \frac{w}{(1+w^2)^{d/2-1}} = \frac{c_\sigma u \log (v)}{2 (d-4) (v-1)} + O(\delta)
    \end{split}
\end{equation}
The details for the asymptotic expansion of $I_2$ are given in Appendix \ref{app:asymptotic-expansion} and here we report the result:
\begin{equation}
    \begin{split}
        I_2 
        &\simeq c_\sigma u^{d/2 -1} \frac{\pi \Gamma(\frac d2 -1)^2}{4 \Gamma(d-2) \sin(\pi (\frac d2 -1))} {}_2 F_1 \left( \frac d2 -1 , \frac d2 -1; d-2 ; 1-v\right)
    \end{split}
\end{equation}
The full integral then takes the form
\begin{equation}
    \begin{split}
        F(u,v) &\underset{c_\sigma \ll 1}{=} 1-  (I_1+I_2) \\
        &\simeq 1-u\bigg(\frac{c_\sigma}{2}\frac{ \log (v)}{ (d-4) (v-1)} +O(u) \bigg) \\
        &-c_\sigma u^{d/2-1} \frac{\pi \Gamma(\frac d2 -1)^2}{4 \Gamma(d-2) \sin(\pi (\frac d2 -1))} {}_2 F_1 \left( \frac d2 -1 , \frac d2 -1; d-2 ; 1-v\right)
    \end{split}
\end{equation}
Combining this result with the small-$c_\sigma$ expansion of $F^\text{ch}(u,v)$, we obtain
\begin{equation}\label{eq:singlet-small-jhat}
    \begin{split}
        f_S (u,v) &\simeq 1 + \hat{j}\bigg[u^{d/2-1}+\left(\frac{u}{v}\right)^{d/2-1} -2 u^{d/2-1} \, _2F_1\left(\frac{d}{2}-1,\frac{d}{2}-1;d-2;1-v\right) \\
        &+\frac{u \log(v)}{v-1} \frac{\eta_\phi(d-2) d  }{(d-4)^2 }\bigg]
    \end{split}
\end{equation}
where $\eta_\phi$ is the anomalous dimension of the fundamental $\phi_i$ field at leading order in large $N$: 
\begin{equation}\label{eq:anomdim}
\begin{split}
\Delta_\phi &= \frac{d}{2}-1+\frac{1}{N} \eta_\phi + O(1/N^2), \qquad \eta_\phi = \frac{2 \Gamma(d-2) \sin(\pi \tfrac{d}{2})}{\pi \Gamma(\tfrac{d}{2}-2)\Gamma(\tfrac{d}{2}+1)} .
\end{split}
\end{equation}
\textbf{Large $\hat{j}$ limit}
\bigskip

We now consider the large-$c_\sigma$ limit, so that
\begin{equation}
    \delta \sqrt{c_\sigma} \gg 1.
\end{equation}
We can approximate $I_1 (u,v)$ as  
\begin{equation}\label{eq:large-cs-asymptotic}
    \begin{split}
        I_1(u,v) &\underset{\delta \sqrt{c_\sigma}\gg 1}{\simeq} \sqrt{c_\sigma a}\int_0^{\infty} dw \frac{J_1(\sqrt{c_\sigma a} w)}{(1+w^2)^{d/2-1}} = 1-\frac{2^{2-\frac{d}{2}} (a c_\sigma)^{\frac{d-2}{4}} K_{1-\frac{d}{2}}\left(\sqrt{a
   c_\sigma}\right)}{\Gamma \left(\frac{d}{2}-1\right)}
    \end{split}
\end{equation}
The error introduced by extending the upper limit of integration to infinity is suppressed by inverse powers of $\delta \sqrt{c_\sigma}$ and positive powers of $\sqrt{a}/\delta$ (recall $\sqrt{a} \ll \delta$): 
\begin{equation}
    \begin{split}
       \sqrt{c_\sigma a}\int_{\delta/\sqrt{a}}^\infty dw \frac{J_1(\sqrt{c_\sigma a} w)}{(1+w^2)^{d/2-1}} &\approx \sqrt{c_\sigma a}\int_{\delta/\sqrt{a}}^\infty dw \frac{J_1(\sqrt{c_\sigma a} w)}{(w^2)^{d/2-1}} \sim O\left(\tfrac{1}{(\sqrt{c_\sigma }\delta)^{1/2}}  \left(\tfrac{\sqrt{a}}{\delta} \right)^{d-2}\right)
    \end{split}
\end{equation}
It turns out that the $I_2$ term is suppressed both in inverse powers of $\delta \sqrt{c_\sigma}$ and positive powers of $\sqrt{a}/\delta$ (see Appendix \ref{app:asymptotic-expansion} for details). Thus, the full integral at small $u$ just comes from the $I_1$ contribution: 
\begin{equation}
    \begin{split}
        F(u,v) &\underset{\delta \sqrt{c_\sigma} \gg 1}{\simeq} 1-  I_1 (u,v) .\\
        &= \frac{2^{2-\frac{d}{2}} (a c_\sigma)^{\frac{d-2}{4}} K_{1-\frac{d}{2}}\left(\sqrt{a
   c_\sigma}\right)}{\Gamma \left(\frac{d}{2}-1\right)}
    \end{split}
\end{equation}
To expand $F(u,v)$ in small $u = a(v-1)/\log(v)$, we must specify how the smallness of $u$ compares to the smallness of $1/c_\sigma$. We consider the double-scaling limit $c_\sigma \to \infty$, $a \to 0$ with $a c_\sigma$ held fixed, so that
\begin{equation}\label{eq:large-csig-hierarchy}
    \frac{1}{\delta^2} \ll c_\sigma \sim \frac{1}{a}.
\end{equation}
We can then rewrite the modified Bessel function as
\begin{equation}
\begin{split}
    K_\nu (x) &= \frac{\pi}{2 \sin(\pi \nu)} \left(I_{-\nu}(x) - I_\nu (x) \right), \quad I_\nu (x) = \sum_{m=0} \frac{1}{m! \Gamma(m+\nu+1)} \left(\frac{x}{2}\right)^{2m+\nu}
\end{split}
\end{equation}
Thus $F (u,v)$ in the double-scaled small-$u$, large-$c_\sigma$ limit is given by
\begin{equation}\label{eq:I1-smallu}
    \begin{split}
        F(u,v) &\simeq 1-\frac{\pi}{\sin(\pi(\frac{d}{2}-1)) \Gamma(\frac{d}{2}-1)}\sum_{n=0}^\infty \frac{1}{n! \Gamma(n+\frac{d}{2})} \left(\frac{a c_\sigma}{4}\right)^{n+d/2-1} \\
        &+ \frac{\pi}{\sin(\pi(\frac{d}{2}-1)) \Gamma(\frac{d}{2}-1)} \sum_{n=1}^\infty \frac{1}{n! \Gamma(n-\frac{d}{2}+2)}\left(\frac{a c_\sigma}{4}\right)^{n}
    \end{split}
\end{equation}
Putting this together with the rest of the singlet contribution to $f_S (u,v)$ gives the following
\begin{equation}\label{eq:f-s-large-csig}
    \begin{split}
       f_S (u,v) &\underset{\hat{j} \gg 1}{\simeq}  1- I_1(u,v) +F^\text{ch}(u,v)
    \end{split}
\end{equation}
where we recall the definition of $F^\text{ch}(u,v)$ in \ref{eq:F-ch}. 
\subsubsection{OPE coefficients at small and large $\hat{j}$}
We can now decompose $f_S(u,v)$ in lightcone blocks. In the lightcone limit of $u\to0$ with fixed $v$, the OPE data is organized by the twist of exchanged operators, $\tau \equiv \Delta - \ell$. The OPE decomposition takes the form
\begin{equation}
\begin{split}\label{eq:lightcone-expansion}
f_S(u, v) &\underset{u \ll 1}{\simeq} 1 + \sum_{\ell=0}^\infty 2^{-\ell}\lambda_{\bar{\mathcal{Z}}^j\mathcal{Z}^j O_\ell}\lambda_{\phi_3 \phi_3 O_\ell} u^{\tau/2} g_{\tau,\ell}(0,v) 
\end{split}
\end{equation}
with $g_{\tau,\ell}$ the leading contribution to the twist-$\tau$, spin-$\ell$ lightcone block
\begin{equation} \label{eq:lightcone-block}
g_{\tau,\ell}(0, v) = (1-v)^\ell {}_2 F_1 \left(\frac{\tau}{2} + \ell, \frac{\tau}{2} + \ell; \tau + 2\ell; 1-v \right) .
\end{equation}
The light-light OPE coefficients $\lambda_{\phi_3 \phi_3 O_\ell}$ are already known at large $N$, and are independent of the charge. We are interested in extracting the heavy-heavy OPE coefficients $\lambda_{\bar{\mathcal{Z}}^j\mathcal{Z}^j O_\ell}$. For this we need the form of the $\phi \times \phi$ OPE at large $N$, which is given by \cite{Alday:2019clp}
\begin{equation}
\begin{split}
\phi^i \times\phi^j \sim \delta^{ij}&
\left[
1+\frac{1}{\sqrt{N}} {\mathcal{J}}^{(\ell)}_S +\frac{1}{N} [\phi \phi]_{n,\ell}^S+\frac{1}{\sqrt{N}}  \sigma+\frac{1}{N} [\sigma,\sigma]_{n,\ell}+\dots\right] \\
+ &\left[
{\mathcal{J}}^{(\ell)}_T+\frac{1}{\sqrt{N}} [\phi \phi]_{n,\ell}^T+\dots\right]
\\ 
+ &\left[
{\mathcal{J}}^{(\ell)}_A+\frac{1}{\sqrt{N}} [\phi \phi]_{n,\ell}^A+\dots\right].
\end{split}
\end{equation}
Here the $\mathcal{J}$ operators are weakly broken higher-spin currents, with the exception of the stress tensor $\mathcal{J}_S^{(2)}$ and the $O(N)$ Noether current $\mathcal{J}_A^{(1)}$, which are exactly conserved. These all have twist $d-2 + O(1/N)$ and are schematically given by
\begin{equation}
    \begin{split}
        \mathcal{J}_S^{(\ell)} &\sim \phi_i \partial_{\mu_1} \dots \partial_{\mu_\ell}\phi^i \\
        \mathcal{J}_T^{(\ell)} &\sim \phi^{(i} \partial_{\mu_1} \dots \partial_{\mu_\ell}\phi^{j)} \\
        \mathcal{J}_A^{(\ell)} &\sim \phi^{[i} \partial_{\mu_1} \dots \partial_{\mu_\ell}\phi^{j]} . \\
    \end{split}
\end{equation}
The order-$\hat{j}$ primary contributions to our singlet channel should correspond to exchanges of an infinite number of singlet currents ${\mathcal{J}}^{(\ell)}_S$ and a single auxiliary field $\sigma$ (the latter of which has twist 2). In other words, we expect the leading twist contribution to take the form
\begin{equation}\label{eq:leading-twist-block-decomposition}
\begin{split}
f_S(u, v) &\underset{u \ll 1}{\simeq} 1 + u^{(d-2)/2}\sum_{\ell=0}^\infty 2^{-\ell}\lambda_{\bar{\mathcal{Z}}^j\mathcal{Z}^j {\mathcal{J}}^{(\ell)}_S}\lambda_{\phi_3 \phi_3 {\mathcal{J}}^{(\ell)}_S}  g_{d-2,\ell}(0,v) + u \lambda_{\bar{\mathcal{Z}}^j\mathcal{Z}^j \sigma}\lambda_{\phi_3 \phi_3 \sigma}  g_{2,0}(0,v).
\end{split}
\end{equation}

\textbf{Small $\hat{j}$}

Plugging in the small-$\hat{j}$ expression for $f_S (u,v)$ from Eq. \ref{eq:singlet-small-jhat} and solving for OPE coefficients for matching powers of $u$, we obtain
\begin{equation}
    \begin{split}
        \lambda_{\bar{\mathcal{Z}}^j\mathcal{Z}^j {\mathcal{J}}^{(\ell)}_S}\lambda_{\phi_3 \phi_3 {\mathcal{J}}^{(\ell)}_S} &= \frac{j}{N} a_{GFF}(\ell) \\
        \lambda_{\bar{\mathcal{Z}}^j\mathcal{Z}^j \sigma}\lambda_{\phi_3 \phi_3 \sigma}  &= \frac{c_\sigma}{2 (4-d)} = \frac{j}{N} \frac{d(d-2)  \eta_\phi }{(d-4)^2}
    \end{split}
\end{equation}
where we used the relation between $\hat{j}$ and $c_\sigma$ at small $\hat{j}$
\begin{equation}
    c_\sigma = \frac{2 d(d-2) \eta_\phi  }{4-d}\hat{j} + O(\hat{j}^2)
\end{equation}
and $a_{GFF}(\ell)$ is the squared OPE coefficient for generalized free fields: 
\begin{equation}
    a_{GFF}(\ell) = \frac{2^{\ell+1} \Gamma \left(\frac{d}{2}+\ell-1\right)^2 \Gamma (d+\ell-3)}{\Gamma \left(\frac{d}{2}-1\right)^2
   \Gamma (\ell+1) \Gamma (d+2 \ell-3)}.
\end{equation}
In the ordinary $O(N)$ model, the OPE coefficients between fundamental scalars and $\mathcal{J}_S^{(\ell)}$ and $\sigma$ are given by \cite{Dey:2016zbg}
\begin{equation}
    \begin{split}
        \lambda_{\phi_3 \phi_3 \mathcal{J}_S^{(\ell)}}^2 &= \frac{1}{N} a_{GFF}(\ell) \\
       \lambda_{\phi_3 \phi_3 \sigma}^2  &= \frac{1}{N} \frac{d(d-2)  \eta_\phi }{(d-4)^2}.
    \end{split}
\end{equation}
Note that the singlet channel squared OPE coefficients begin at order $1/N$. From the above we can extract the OPE coefficients for the charged operators at leading order in small $\hat{j}$; they are simply $j$ times the fundamental scalar OPE coefficients
\begin{equation}
    \begin{split}
        \lambda_{\bar{\mathcal{Z}}^j\mathcal{Z}^j \mathcal{J}_S^{\ell}}&= j\lambda_{\phi_3 \phi_3 \mathcal{J}_S^{\ell}} \\
         \lambda_{\bar{\mathcal{Z}}^j\mathcal{Z}^j \sigma}&=  j\lambda_{\phi_3 \phi_3 \sigma}. 
    \end{split}
\end{equation}

\textbf{Large $\hat{j}$}

We repeat the lightcone OPE analysis done in the small-$\hat{j}$ expansion. For the twist-2 lightcone block, the $\sigma$ exchange has the OPE coefficient
\begin{equation}\label{eq:sigmaOPE}
    \begin{split}
        \lambda_{\bar{\mathcal{Z}}^j\mathcal{Z}^j \sigma}\lambda_{\phi_3 \phi_3 \sigma} &= \frac{c_\sigma}{2 (4-d)}
    \end{split}
\end{equation}
For the twist-$(d-2)$ lightcone block, the weakly broken higher spin currents have OPE coefficients
\begin{equation}
    \begin{split}
        \lambda_{\bar{\mathcal{Z}}^j\mathcal{Z}^j \mathcal{J}^{(2)}_S}\lambda_{\phi_3 \phi_3 \mathcal{J}^{(2)}_S} &=  \frac{2^{1-d} \Gamma \left(2-\frac{d}{2}\right) c_{\sigma }^{d/2}}{\Gamma
   \left(\frac{d}{2}\right)}\left(1+\frac{(d-2) d^2}{24 c_{\sigma }}\right)\\
        \lambda_{\bar{\mathcal{Z}}^j\mathcal{Z}^j \mathcal{J}^{(4)}_S}\lambda_{\phi_3 \phi_3 \mathcal{J}^{(4)}_S} &= \frac{2^{-d-1} \Gamma \left(2-\frac{d}{2}\right) c_{\sigma }^{\frac{d}{2}+1}}{3 \Gamma
   \left(\frac{d}{2}\right)} \left( 1 +\frac{(d+2) (d (d (d+5)+10)-24)}{24 (d+3) c_{\sigma }}\right) \\
        \lambda_{\bar{\mathcal{Z}}^j\mathcal{Z}^j \mathcal{J}^{(6)}_S}\lambda_{\phi_3 \phi_3 \mathcal{J}^{(6)}_S} &= \frac{2^{-d-2} \Gamma \left(2-\frac{d}{2}\right) c_{\sigma }^{\frac{d}{2}+2}}{45 \Gamma
   \left(\frac{d}{2}\right)} \left(1+\frac{(d+2) (d+4) (d (d+11)+34)}{24 (d+7) c_{\sigma }} \right) .  \\
    \end{split}
\end{equation}
For general spin-$\ell$ higher spin currents with $\ell\geq4$ we find the pattern
\begin{equation}
\begin{split}\label{eq:higher-spin-OPE}
    &\lambda_{\bar{\mathcal{Z}}^j\mathcal{Z}^j \mathcal{J}^{(\ell)}_S}\lambda_{\phi_3 \phi_3 \mathcal{J}^{(\ell)}_S} = \frac{2^{2-d} \Gamma \left(2-\frac{d}{2}\right) c_{\sigma }^{\frac{d}{2}+\frac{\ell}{2}-1}}{\ell! \Gamma \left(\frac{d}{2}\right)} \bigg(1 + \frac{1}{c_\sigma}B^{(1)}_\ell\bigg) \\
  &B^{(1)}_\ell  = \frac{1}{24(d+2 \ell-5)}\bigg(4
   \ell^4+8 (d-5) \ell^3 +\left(9 d^2-60 d+128\right) \ell^2\\ 
   &+(d (d (5 d-46)+140)-160) \ell +(d-5) (d-4) (d-2)^2\bigg) \bigg) 
\end{split}
\end{equation}
while the subleading correction for the $\ell=2$ case of the stress tensor is exceptional. Odd-spin OPE coefficients are zero, as they must be for the singlet channel. The spin-0 OPE coefficient is also appropriately zero, since the only spin-0 singlet is the twist-2 auxiliary field. The stress-tensor OPE coefficients are constrained by the Ward Identity to be
\begin{equation}
    \begin{split}
        \lambda_{OOT} &= \frac{d \Delta_O}{(d-1)\sqrt{C_T}}, \qquad C_T = N \frac{d}{d-1}\left(1 + O(1/N)\right).
    \end{split}
\end{equation}
This indeed matches the above expression for $\lambda_{\bar{\mathcal{Z}}^j\mathcal{Z}^j \mathcal{J}^{(2)}_S}\lambda_{\phi_3 \phi_3 \mathcal{J}^{(2)}_S}$, as one can see by plugging in the large-$\hat{j}$ value of $\Delta_j$ from Eq. \ref{eq:deltaj}:
\begin{equation}
    \begin{split}
        \lambda_{\bar{\mathcal{Z}}^j\mathcal{Z}^j T}\lambda_{\phi_3 \phi_3 T} &= \left( \frac{d}{d-1}\right) \frac{\Delta_j \Delta_\phi}{N} \\
        &= \frac{2^{1-d} \Gamma \left(2-\frac{d}{2}\right)}{\Gamma \left(\frac{d}{2}\right)}c_\sigma^{d/2}\left(1+\frac{(d-2) d^2}{24 c_\sigma} +O(1/c_\sigma^2) \right).
    \end{split}
\end{equation}
The thermodynamic limit is reached by mapping the theory to the cylinder and taking the cylinder radius $R$ to infinity while keeping the energy density $\mathcal{E}$ and the charge density $q$ fixed. Since the one-point function of a light primary of scaling dimension $\Delta_L$ in the heavy state on the cylinder is proportional to $\lambda_{HHL}/R^{\Delta_L}$, operators contributing nontrivially to the OPE in the thermodynamic limit must satisfy
\begin{equation}
0<\left|\lim_{R\to\infty}\frac{\lambda_{HHL}}{R^{\Delta_L}}\right|<\infty.
\end{equation}
In other words, since $\Delta_H\sim R^d$ at fixed energy density, we require
\begin{equation}
\lambda_{HHL}\sim \Delta_H^{\Delta_L/d}.
\end{equation}
This is consistent with the observed $c_\sigma$ scaling of all OPE coefficients computed above. Further, because the light-light OPE data is unchanged from the underlying vacuum CFT data, we can see that the heavy-heavy OPE coefficients interpolate between the following behaviors at small and large $\hat{j}$: 
\begin{equation}\label{eq:ope-large-small-jhat}
    \begin{split}
    \lambda_{\bar{\mathcal{Z}}^j\mathcal{Z}^j \sigma}&=\frac{\sqrt{N}c_\sigma}{2 \sqrt{d(d-2)  \eta_\phi }}=\frac{\sqrt{N}}{2 \sqrt{d(d-2)  \eta_\phi }} \begin{cases}
         \dfrac{2 d(d-2)  \eta_\phi }{4-d} \hat{j} & \hat{j} \ll 1 \\
         \left(\dfrac{2^d \Gamma \left(\frac{d}{2}\right)}{d \Gamma
   \left(-\frac{d}{2}\right)}\hat{j}\right)^{\frac{2}{d-1}}     & \hat{j} \gg 1
        \end{cases} \\
        \lambda_{\bar{\mathcal{Z}}^j\mathcal{Z}^j T}&= \sqrt{\frac{d}{d-1}}\frac{\Delta_j}{\sqrt{N}}\\
        \lambda_{\bar{\mathcal{Z}}^j\mathcal{Z}^j \mathcal{J}^{(\ell)}_S} &\underset{\ell\geq4}{=} \frac{\sqrt{N}}{\sqrt{a_{GFF}(\ell)}}\begin{cases} a_{GFF}(\ell) \dfrac{c_\sigma (4-d)}{2 (d-2) d \eta_\phi } & \hat{j} \ll 1 \\
        \\
            \dfrac{2^{2-d} \Gamma \left(2-\frac{d}{2}\right) c_{\sigma }^{\frac{d}{2}+\frac{\ell}{2}-1}}{\ell! \Gamma\left(\frac{d}{2}\right)}\left( 1+ \frac{1}{c_\sigma}B^{(1)}_\ell+ O(\frac{1}{c_\sigma^2})\right) & \hat{j} \gg 1,
        \end{cases}
    \end{split}
\end{equation}
where we have verified that the stress tensor Ward Identity is satisfied to leading order in small $c_\sigma$ and to subleading order in large $c_\sigma$. Note that everything is leading order in the large-$N$ saddle. In particular, we have omitted charge-independent $1/N$ corrections to the vacuum OPE data, as well as corrections arising from fluctuations around the large-charge saddle.

\bigskip

As an independent check of the leading large-charge behavior
of the OPE coefficients, we recover these results in
Appendix~\ref{app:large-volume} by performing a short-distance
expansion of the correlator in the large-volume limit at
fixed charge density.

\subsubsection{Higher twist OPE data}\label{ssec:higher-twist}
While the operators $\{\sigma, \mathcal{J}_S^{(\ell)}\}$ in the leading-twist singlet channel contribute at leading order in large $N$ regardless of the value of $\hat{j}$, the higher-twist contributions to the full OPE become important when $\hat{j} \gtrsim O(1)$. This is because heavy-heavy-light OPE coefficients of higher-twist operators such as the composite $\sigma^n$ are enhanced by powers of $N$. An analogous situation happens in the thermal $O(N)$ model, where thermal one-point functions of $\sigma^n$ composites and double-twist operators $[\phi\phi]_{n,\ell}$ have inverse large-$N$ scaling compared to their zero-temperature OPE coefficients \cite{Iliesiu:2018fao}. To be more explicit, the three-point function of the renormalized composite operator $\sigma^n$ with the two heavy operators at the saddle point is given by 
\begin{equation}\label{eq:sigma-n-3point}
    \frac{\langle \bar{\mathcal{Z}}^j(\infty) \sigma^n (x) \mathcal{Z}^j(0)\rangle}{\langle\bar{\mathcal{Z}}^j(\infty) \mathcal{Z}^j(0)\rangle} = \frac{c_\sigma^n}{|x|^{2n}}+O(1/N).
\end{equation}
Meanwhile, the two-point function of the un-normalized $\sigma$ field has normalization $ C_{\sigma \sigma} \sim O(1/N)$, so large-$N$ factorization indicates that $ C_{\sigma^n \sigma^n} \sim n! C_{\sigma\sigma}^n \sim O(1/N^n)$. The product of OPE coefficients for the exchanged $\sigma^n$ thus scales as $c_\sigma^n $:
\begin{equation}
    \begin{split}
\frac{\tilde{\lambda}_{\bar{\mathcal{Z}}^j\mathcal{Z}^j \sigma^n}}{\sqrt{C_{\sigma^n\sigma^n}}} \sim N^{n/2}c_\sigma^n, \quad \frac{\tilde{\lambda}_{\phi \phi \sigma^n}}{\sqrt{C_{\sigma^n\sigma^n}}} \sim N^{-n/2} &\implies \frac{\tilde{\lambda}_{\bar{\mathcal{Z}}^j\mathcal{Z}^j \sigma^n}\tilde{\lambda}_{\phi \phi \sigma^n}}{ C_{\sigma^n\sigma^n}} \sim c_\sigma^n . \\
    \end{split}
\end{equation}
That is, it is no longer suppressed in powers of $N$. Here we use a tilde to denote OPE coefficients of un-normalized exchanged operators and no tilde to denote unit normalized ones:
\begin{equation}
    \lambda_{HHL} = \frac{\tilde{\lambda}_{HHL}}{\sqrt{C_{LL}}}.
\end{equation}
In fact, we can be more explicit about the value of the $\sigma^n$ OPE coefficients. In our normalization, $C_{\sigma \sigma}$ is given by (see e.g. \cite{Fei:2014yja})
\begin{equation}
    \langle \sigma(x) \sigma(0) \rangle = \frac{C_{\sigma\sigma}}{|x|^{4}}, \qquad C_{\sigma \sigma} = \frac{1}{N}\frac{2^{d+2} \sin \left(\frac{\pi  d}{2}\right) \Gamma \left(\frac{d-1}{2}\right)}{\pi ^{3/2} \Gamma
   \left(\frac{d}{2}-2\right)}.
\end{equation}
Since Eq. \ref{eq:sigma-n-3point} is exact in $c_\sigma$ at leading order in the large-$N$ saddle, the $\lambda_{\bar{\mathcal{Z}}^j\mathcal{Z}^j \sigma^n}$ coefficients are just given by Eq. \ref{eq:sigma-n-3point} divided by the normalization factor
\begin{equation}\label{eq:HHL-sigma}
    \lambda_{\bar{\mathcal{Z}}^j\mathcal{Z}^j \sigma^n} = \frac{\tilde{\lambda}_{\bar{\mathcal{Z}}^j\mathcal{Z}^j \sigma^n}}{\sqrt{C_{\sigma^n\sigma^n}}}  = \frac{c_\sigma^n N^{n/2}}{\sqrt{n!}}\left(\frac{\pi ^{3/2} 2^{-d-2}  \csc \left(\frac{\pi  d}{2}\right) \Gamma
   \left(\frac{d}{2}-2\right)}{\Gamma \left(\frac{d-1}{2}\right)}\right)^{n/2}\left(1 + O(\tfrac{1}{N})\right). 
\end{equation}
In terms of the higher-twist \textit{vacuum} OPE coefficients, we cannot solve for $\lambda_{\phi \phi \sigma^n}$ for general $n$, but we can use the asymptotic expansion of $f_S (u,v)$ from Eq. \ref{eq:f-s-large-csig} to extract a weighted sum of twist-$2n$ OPE coefficients. Operators with twist $2n$ contribute to the $u^n$ terms in $f_S (u,v)$, which is contained in the $I_1 (u,v)$ integral. At large $\hat{j}$, this is just the second line of Eq. \ref{eq:I1-smallu}. We can call this the ``analytic'' contribution, since it involves only integer powers of $u$ for generic $d\in (2,4)$:
\begin{equation}\label{eq:Fanalytic}
    F(u,v)_\text{analytic} \equiv \frac{\pi}{\sin(\pi(\frac{d}{2}-1)) \Gamma(\frac{d}{2}-1)} \sum_{n=1}^\infty \frac{1}{n! \Gamma(n-\frac{d}{2}+2)}\left(\frac{u\log(v) c_\sigma}{4(v-1)}\right)^{n}.
\end{equation}
Note that the above is an asymptotic limit. As we take $v\to 1$ limit (our regime of interest), the asymptotic limit is
\begin{equation}\label{eq:double-scale-u-csig}
    u\to 0, \quad c_\sigma \to \infty, \quad u c_\sigma \text{ fixed} .
\end{equation}
To understand which OPE data this limit selects in a conformal block decomposition, suppose we had the full expression for the multi-$\sigma$ composite operator contribution to $F(u,v)$, denoted $F(u,v)|_{[\sigma^n]_{k,\ell}}$. Here  the notation $[\sigma^n]_{k,\ell}$ denotes spin $\ell$, twist $2n+2k$ primaries made of $n$ $\sigma$-composites, of the schematic form 
\begin{equation}
   [\sigma^n]_{k,\ell}=  \sigma^{n-1} \partial^{2k}\partial_{\mu_1} \dots \partial_{\mu_\ell} \sigma .
\end{equation}
We would have the following conformal block decomposition
\begin{equation}\label{eq:Fuv-multi-sig}
\begin{split}
    F(u,v)|_{[\sigma^n]_{k,\ell}} &= \sum_O 2^{-\ell_O}\lambda_{\bar{\mathcal{Z}}^j\mathcal{Z}^j O}\lambda_{\phi \phi O} u^{\tau_O/2} g_{\tau_O, \ell}(u,v) \\
    &= \sum_{n=1}^\infty \sum_{\ell = 0, 2, 4, \dots} 2^{-\ell} a_{2n, \ell} u^{n} \sum_{k=0}^\infty u^k g^{(k)}_{2n, \ell}(v) 
\end{split}
\end{equation}
where we have expanded the conformal blocks in powers of $u$ for subleading contributions to the lightcone block and defined $a_{\tau,\ell}$ as 
\begin{equation}
    a_{\tau,\ell} \equiv \sum_{O_{\tau,\ell}}\lambda_{\bar{\mathcal{Z}}^j\mathcal{Z}^j O}\lambda_{\phi \phi O}.
\end{equation}
Because $a_{2n,\ell}$ contains contributions from $\sigma$ composites made up of at most $n$ $\sigma$ fields, we generically have the scaling
\begin{equation}
    a_{2n,\ell} \sim O(c_\sigma^n).
\end{equation}
If we plug this into Eq. \ref{eq:Fuv-multi-sig} and take the double-scaling limit in Eq. \ref{eq:double-scale-u-csig}, we see that only the leading lightcone block contributions survive at each twist, giving a sum over powers of $(c_\sigma u)^n$. Further taking $v\to 1$ selects scalar exchanged operators, and we have 
\begin{equation}
\begin{split}
    F(u,1)|_{[\sigma^n]_{k,\ell}} \underset{\substack{u\to 0 \\ c_\sigma \to \infty \\ u c_\sigma \text{ fixed}}}{\simeq} \sum_{n=1}^\infty b_n (c_\sigma u)^n , \qquad b_n = \lim_{c_\sigma \to \infty}\frac{a_{2n,0}}{c_\sigma^n} .
\end{split}
\end{equation}
We can now precisely identify the coefficients of the expansion in Eq. \ref{eq:Fanalytic}: they are weighted twist-$2n$ OPE coefficients, truncated to leading order in the large-$c_\sigma$ expansion. Taking $v\to 1$ in Eq. \ref{eq:Fanalytic}, we can read off $b_n$: 
\begin{equation}
    \begin{split} \label{eq:higher-twist-cb-coeffs}
        b_n &= \frac{\Gamma(2-\frac{d}{2})}{4^n n! \Gamma(2-\frac{d}{2}+n)}.
    \end{split}
\end{equation}
This result is independently verified in
Appendix~\ref{app:large-volume} using the large-volume limit
of the correlator at fixed charge density. In general, we cannot extract individual OPE coefficients such as $\lambda_{\phi \phi \sigma^n}$ due to the mixing between twist-$2n$ primaries for $n\geq 3$. However, the lack of mixing for $n=1,2$ allows us to immediately extract $\lambda_{\phi \phi \sigma}$ and $\lambda_{\phi \phi \sigma^2}$:
\begin{equation}
    \lambda_{\phi \phi \sigma^n} = \frac{1}{\sqrt{n!}N^{n/2}} \frac{\Gamma(2-\frac{d}{2})}{ \Gamma
   \left(2-\frac{d}{2}+n\right)} \left(\frac{2^{d-2} \sin \left(\frac{\pi  d}{2}\right) \Gamma
   \left(\frac{d-1}{2}\right)}{\pi^{3/2}\Gamma \left(\frac{d}{2}-2\right)}\right)^{n/2}, \quad n = 1,2
\end{equation}
At $n=1$ this matches the standard result tabulated in \cite{Henriksson:2022rnm}, and at $n=2$ it matches the more recent result in Eq. 3.21 of \cite{Alday:2019clp}.

\subsubsection{Resolving the mixing for $n=3$}\label{ssec:unmixing}
We will now show that for $n=3$ the above data give a linear constraint on two OPE coefficients, which, when combined with other constraints from the literature, allows us to determine these OPE coefficients, including a previously unknown one --- $\lambda_{\phi\phi\sigma^3}$. But first we will need to resolve operator mixing.\footnote{Throughout this subsection we assume generic $d$. At $d=3$, the scalar singlet $T_{\mu\nu}T^{\mu\nu}$ also has dimension six at $N=\infty$ and must be included in the mixing analysis (see also~\cite{Henriksson:2022rnm}).} At $N=\infty$ we have two primaries,
\begin{equation}
    \sigma^3 \qquad \text{and} \qquad [\sigma \sigma]_{1,0} \equiv \sigma \Box \sigma - \frac{2 \Delta_\sigma + 2 - d}{2 \Delta_\sigma} (\partial \sigma)^2\,,
\end{equation}
both of which have scaling dimension $6$ (at $N=\infty$ we have $\Delta_\sigma = 2$). However, when we turn on $1/N$ corrections, operator mixing can occur and  the true primaries will be the linear combinations
\begin{equation}
    \begin{split} \label{eq:mixing}
        \mathcal{O}_{\sigma^3} &= \sigma^3 + \frac{\alpha_1}{N} [\sigma\sigma]_{1,0} + \frac{\alpha_2}{N} \Box \sigma^2 + \frac{\alpha_3}{N^2} \Box^2 \sigma \\
        \mathcal{O}_{[\sigma\sigma]} &= [\sigma \sigma]_{1,0} + \beta_1 \sigma^3 + \frac{\beta_2}{N} \Box \sigma^2 + \frac{\beta_3}{N}\Box^2\sigma
    \end{split}
\end{equation}
where $\alpha_i$ and $\beta_i$ are the mixing coefficients, which are $O(1)$ in our conventions with the large $N$ scaling specified separately as in \ref{eq:mixing}. The values of some of the mixing coefficients were calculated in \cite{Derkachov:1997gc, Derkachov:1998js}. The coefficient in front of the $n = 3$ block in the above derivation is
\begin{equation}
    \lambda_{\phi\phi \mathcal{O}_{\sigma^3}} \frac{\tilde{\lambda}_{\bar{\mathcal{Z}}^j\mathcal{Z}^j \mathcal{O}_{\sigma^3}}}{\sqrt{C_{\mathcal{O}_{\sigma^3}\mathcal{O}_{\sigma^3}}}} + \lambda_{\phi\phi \mathcal{O}_{[\sigma\sigma]}} \frac{\tilde{\lambda}_{\bar{\mathcal{Z}}^j\mathcal{Z}^j \mathcal{O}_{[\sigma\sigma]}}}{\sqrt{C_{\mathcal{O}_{[\sigma\sigma]}\mathcal{O}_{[\sigma\sigma]}}}}
\end{equation}
Expanding everything to the leading order in large $N$ (keeping $c_\sigma$ finite for now) yields
\begin{equation}
\begin{split}
    \tilde{\lambda}_{\bar{\mathcal{Z}}^j\mathcal{Z}^j \mathcal{O}_{\sigma^3}} &= c_\sigma^3 + O(1/N) \\
   \tilde{\lambda}_{\bar{\mathcal{Z}}^j\mathcal{Z}^j \mathcal{O}_{[\sigma\sigma]}} &= (2-d) c_\sigma^2 + \beta_1 c_\sigma^3 + O(1/N) 
\end{split}
\end{equation}
This means that when we take $c_\sigma \to \infty$, $\tilde{\lambda}_{\bar{\mathcal{Z}}^j \mathcal{Z}^j\mathcal{O}_{[\sigma\sigma]}}$ does not drop out, but contributes the piece proportional to $\beta_1$. The 2-point function normalizations are 
\begin{equation}
\begin{split}
    C_{\mathcal{O}_{\sigma^3}\mathcal{O}_{\sigma^3}} &= C_{\sigma^3 \sigma^3} \left( 1 + O(N^{-1})\right) = 6 C_{\sigma\sigma}^3 + \ldots \\
    C_{\mathcal{O}_{[\sigma\sigma]}\mathcal{O}_{[\sigma\sigma]}} &= \underbrace{C_{[\sigma \sigma] [\sigma\sigma]} }_{\sim N^{-2}}+ 2 \beta_1 \underbrace{C_{[\sigma\sigma] \sigma^3}}_{\sim N^{-3}} + \ldots \\
    &= 2d(d-6)(d-10)C_{\sigma\sigma}^2 + O(N^{-3})
\end{split}
\end{equation}
Here we have neglected all subleading terms, which means that the mixing does not affect the normalization factors at leading order. If we now divide by $c_\sigma^3$ and take the limit $c_\sigma \to \infty$ we get 
\begin{equation}\label{eq:ope-linear}
    \lambda_{\phi\phi \mathcal{O}_{\sigma^3}} \frac{1}{\sqrt{6 C_{\sigma\sigma}^3}} + \lambda_{\phi\phi \mathcal{O}_{[\sigma\sigma]}} \frac{\beta_1}{\sqrt{2d(d-6)(d-10)C_{\sigma\sigma}^2}} = \frac{1}{48(4-d)(6-d)(8-d)}
\end{equation}
where the right-hand side is just $b_{n=3}$ from \ref{eq:higher-twist-cb-coeffs}. The precise value of $\beta_1$ is \cite{Derkachov:1997gc, Derkachov:1998js} (also see \cite{Csipes:2026nyo} for a recent derivation) 
\begin{equation}
    \beta_1 = - \frac{2d (d-3)(d-10)}{d^2 - 34d + 96}\,.
\end{equation}
With this input, Eq. \ref{eq:ope-linear} becomes a linear constraint connecting the two OPE coefficients $\lambda_{\phi\phi\mathcal{O}_{\sigma^3}}$ and $\lambda_{\phi\phi \mathcal{O}_{[\sigma\sigma]}}$. A similar equation was recently derived in 5.27 of \cite{Csipes:2026nyo} using BCFT methods. Converting their result into our conventions, it reads
\begin{align}
    \lambda_{\phi\phi \mathcal{O}_{\sigma^3}}  \frac{1}{\sqrt{6}} \left( \frac{(d-2)(d-4)}{4 \sqrt{C_{\sigma\sigma}}} \right)^3 &+ \lambda_{\phi\phi\mathcal{O}_{[\sigma\sigma]}} \left( \frac{(d-2)(d-4)}{4} \right)^2 \frac{d+ \beta_1 \frac{(d-2)(d-4)}{4}}{\sqrt{2d(d-6)(d-10)C_{\sigma\sigma}^2}}=  \nonumber\\ 
    &=\frac{(6-d)\left((d-4)(d-2)\right)^2}{3072 (d-10)(d-8)} \label{eq:ope-linear-2}\,.
\end{align}
Equations \ref{eq:ope-linear} and \ref{eq:ope-linear-2} are two equations in two unknowns which can be solved for the OPE coefficients:
\begin{equation}
\begin{split}
    \lambda_{\phi\phi\mathcal{O}_{\sigma^3}} &= \frac{1}{N^{3/2}}\frac{2 \sqrt{3} \left(3 d^2-30 d+64\right) \left(\frac{(d-2) d \sin \left(\frac{\pi  d}{2}\right) \Gamma (d-2)}{\Gamma \left(\frac{d}{2}-2\right) \Gamma
   \left(\frac{d}{2}+1\right)}\right)^{3/2}}{\pi ^{3/2} (4-d) (6-d) (8-d) \left(d^2-34 d+96\right) } \\
   \lambda_{\phi\phi\mathcal{O}_{[\sigma\sigma]}} &= \frac{1}{N}\frac{2 \sqrt{2} (d-2) \sqrt{d} \sin \left(\frac{\pi  d}{2}\right) \Gamma (d-2)}{3 \pi  (8-d) \sqrt{(6-d) (10-d)}  \Gamma \left(\frac{d}{2}-2\right) \Gamma
   \left(\frac{d}{2}+1\right)} \label{eq:ope-double-twist}
\end{split}
\end{equation}

The square of the OPE coefficient of the double trace operator, $\lambda_{\phi\phi \mathcal{O}_{[\sigma\sigma]}}^2$, was already calculated in 3.21 of \cite{Alday:2019clp}:
\begin{equation}
    \lambda^2_{\phi\phi\mathcal{O}_{[\sigma\sigma]}} = \frac{2d (d-2)^2 \eta_\phi^2}{9 N^2 (d-6)(d-8)^2 (d-10)}
\end{equation}
One can directly verify that this is indeed the square of \ref{eq:ope-double-twist}, which serves as a nontrivial check of our results. Thus we have managed to fix the sign of $\lambda_{\phi\phi\mathcal{O}_{[\sigma\sigma]}}$ and furthermore obtained the OPE coefficient $\lambda_{\phi\phi \mathcal{O}_{\sigma^3}}$ which is to our knowledge a new result.

\section{Finite density on the cylinder}\label{sec:finite-density}

\subsection{Chemical potential}
The HHLL correlator analyzed in Section 2 can also be computed starting from the critical $O(N)$ model at finite chemical potential \cite{Alvarez-Gaume:2019biu}. It is natural to perform the calculation on the cylinder, where heavy operator insertions prepare a state of fixed charge. This is also a convenient starting point for our later analysis of the Regge limit in Sec. \ref{subs3a}. 

We start by introducing a chemical potential $\mu$ coupled to the $U(1)$ charge associated with rotations in the $[\phi_1 , \phi_2]$-plane. Let us first rewrite the critical $O(N)$ action on the cylinder so that it contains the $\mathcal{Z}$ and $\bar{\mathcal{Z}}$ fields, which we redefine here with a slightly different normalization compared to the previous section (c.f. Eq. \ref{eq:Z-normalization}):
\begin{equation}
    \mathcal{Z} = \frac{1}{\sqrt{2}}(\phi_1+i \phi_2), \quad \bar{\mathcal{Z}} = \frac{1}{\sqrt{2}}(\phi_1 - i \phi_2).
\end{equation}
The action on the cylinder takes the form
\begin{equation} \label{eq:ON-action-cylinder}
    S = \int d\tau d^{d-1} \Omega \left( \nabla_\mu \mathcal{Z} \nabla^\mu \bar{\mathcal{Z}} + \frac{1}{2} \nabla_\mu \phi_a \nabla^\mu \phi^a + \left(\frac{(d-2)^2}{4} + \sigma\right) \left( \frac{1}{2} \phi_a \phi^a + |\mathcal{Z}|^2 \right)\right)\,.
\end{equation}
Here the index $a$ runs only over the range $3, 4, ... , N$ and the $\frac{(d-2)^2}{4}$ term appears from the conformal coupling to curvature on the cylinder. Also recall that we confine $d$ to the range $2<d<4$. The $U(1)$ rotation $\mathcal{Z} \to e^{i\alpha}\mathcal{Z}$ has the corresponding conserved charge 
\begin{equation}\label{eq:charge}
    Q = \int d^{d-1} \Omega \, \left( \bar{\mathcal{Z}}\partial_\tau \mathcal{Z} -\mathcal{Z}\partial_\tau \bar{\mathcal{Z}} \right)\,,
\end{equation}
whose eigenvalues we denote $j$. We couple this charge to a chemical potential $\mu$ and consider the theory with the Hamiltonian $H - \mu Q$. This can be viewed as the zero temperature limit of the grand-canonical ensemble $e^{-\beta (H - \mu Q)}$. We expect this approach to recover the original theory in the large charge state $|\mathcal{Z}^j\rangle$. Indeed, the $\beta \to \infty$ limit selects the state that minimizes $H - \mu Q$, which is $|\mathcal{Z}^j \rangle$ (here $j$ depends on $\mu$ by the saddle point relation $\mu = \frac{\partial E_j}{\partial j} = \frac{\partial \Delta_j}{\partial j}$).

Adding the chemical potential term has the overall effect of shifting the time derivatives of the $\mathcal{Z}$ and $\bar{\mathcal{Z}}$ fields by $\pm \mu$ in the action:
\begin{equation}
\begin{split} \label{eq:action-cylinder-chem-pot}
    S' &= \int d\tau d^{d-1}\Omega  \bigg((\partial_\tau - \mu)\bar{\mathcal{Z}}' (\partial_\tau+\mu)\mathcal{Z}' + |\nabla_{S^{d-1}} \mathcal{Z}'|^2 \\
    &+(\tfrac{(d-2)^2}{4}+\sigma )|\mathcal{Z}'|^2+ \frac{1}{2}\phi_a(-\nabla_{R\times S^{d-1}}^2+\tfrac{(d-2)^2}{4}+\sigma )\phi^a \bigg)\,.
\end{split}
\end{equation}
The primed $\mathcal{Z}'(\tau)$ operators evolve with respect to the shifted Hamiltonian $H - \mu Q$, and are related to the unprimed $\mathcal{Z}(\tau)$ in the original action by
\begin{equation}\label{eq:prime-to-unprime}
    \mathcal{Z}(\tau) = e^{\mu \tau} \mathcal{Z}'(\tau), \qquad  \bar{\mathcal{Z}}(\tau) = e^{-\mu \tau} \bar{\mathcal{Z}}'(\tau).
\end{equation}
We consider a homogeneous saddle-point ansatz that extremizes $S'$
\begin{equation}\label{eq:cylinder-saddle}
    \mathcal{Z}'_\mathrm{cl} = \sqrt{N} v , \quad\bar{\mathcal{Z}}'_\mathrm{cl} = \sqrt{N} v ,\qquad \sigma_\mathrm{cl} = c_\sigma \,.
\end{equation}
Inserting this into the action \eqref{eq:action-cylinder-chem-pot} and varying with respect to $v$ gives the equation,
\begin{equation} \label{eq:v-saddle1}
    \left[ -\mu^2 + \frac{(d-2)^2}{4} + c_\sigma \right]v = 0\,
\end{equation}
while plugging Eq. \ref{eq:cylinder-saddle} into \eqref{eq:charge} given \eqref{eq:prime-to-unprime} gives
\begin{equation}\label{eq:vsq-saddle}
    v^2= \frac{j}{2 N \mu  \text{Vol}(S^{d-1})}.
\end{equation}
There are two solutions to \eqref{eq:v-saddle1}: either $v=0$, or $\mu^2 = \frac{(d-2)^2}{4} + c_\sigma = \alpha^2$. The first case, $v=0$, corresponds to the uncharged saddle and is consistent with $c_\sigma = 0$. In this regime, the Euclidean action for $\mathcal{Z}$ develops a mass term with effective mass $\frac{(d-2)^2}{4} - \mu^2$, which means that the corresponding vacuum stays stable for as long as $\mu^2 < \frac{(d-2)^2}{4}$. When this threshold is crossed, the system shifts to the new saddle with non-zero $v$ and $\mu^2 = \frac{(d-2)^2}{4} + c_\sigma$. This is the large charge saddle that we are interested in.

We can verify the relation $\mu^2 = \frac{(d-2)^2}{4} + c_\sigma$ by directly computing the saddle point equation $\mu = \frac{\partial \Delta_j}{\partial j}$. In \cite{Giombi:2020enj}, an implicit formula for $\Delta_j$ was given,
\begin{equation} \label{eq:Delta-j}
    \Delta_j = N \left[ f(c_\sigma) + \hat{j} \sqrt{\left( \frac{d}{2} - 1\right)^2 + c_\sigma} \right]\,,
\end{equation}
where $f(c_\sigma) = - \frac{c_\sigma}{d-2}\int_0^\infty dt \, \frac{J_2(\sqrt{c_\sigma}t)}{t (2\cosh t - 2)^{d/2 -1}}$ and the dependence of $c_\sigma$ on $j$ is such that it satisfies the equation
\begin{equation} \label{eq:c-sigma-saddle}
    \frac{d}{d c_\sigma} \left[ f(c_\sigma) + \hat{j} \sqrt{\left( \frac{d}{2} - 1 \right)^2 + c_\sigma} \right] = 0\,.
\end{equation}
Taking the derivative of \ref{eq:Delta-j} with respect to $j$ readily gives
\begin{equation}
    \mu = \frac{\partial \Delta_j}{\partial j} = \sqrt{\left( \frac{d}{2} -1\right)^2 + c_\sigma} + N \frac{d c_\sigma}{d j} \frac{d}{d c_\sigma} \left[ f(c_\sigma) + \hat{j} \sqrt{\left( \frac{d}{2} -1 \right)^2 + c_\sigma} \right]\,.
\end{equation}
The second term cancels due to \ref{eq:c-sigma-saddle} and we are indeed left with the anticipated result $\mu^2 = \frac{(d-2)^2}{4} + c_\sigma$.

At this saddle point, the neutral $\phi^a$ fields have a Gaussian action with an effective mass
\begin{equation}\label{eq:mass-sigma}
    m_\sigma^2 = \frac{(d-2)^2}{4}+c_\sigma\,,
\end{equation}
so their propagator can be obtained by inverting the quadratic operator for a free massive scalar on the cylinder. We set $G_\phi (x,x') \equiv \langle \phi_3 (x) \phi_3 (x') \rangle $ with $x = (\tau, \Omega)$. We have
\begin{equation}
    \begin{split} \label{eq:KG-for-Greens-function}
       (-\nabla_{R\times S^{d-1}}^2+m_\sigma^2) G_\phi(x,x') &= \delta^{(d)}(x,x')
    \end{split}
\end{equation}
Assuming $G(x,x')$ has translation invariance in $\tau$ and rotation invariance in $\Omega$, it admits the following spectral decomposition in terms of the eigenfunctions of the cylinder Laplacian
\begin{equation}
    G(x,x') = \int \frac{d\omega}{2\pi}e^{i \omega (\tau-\tau')}\sum_{l,m}g_l (\omega) Y_{lm}(\Omega)Y^*_{lm}(\Omega')\,.
\end{equation}
To solve for $g_l$, we apply the quadratic operator which gives
\begin{equation}
    \begin{split}
        (-\nabla_{R\times S^{d-1}}^2+m_\sigma^2)G(x,x') &= \int \frac{d\omega}{2\pi}e^{i \omega (\tau-\tau')}\sum_{l,m}g_l (\omega) (\omega^2+l(l+d-2)+m_\sigma^2)Y_{lm}(\Omega)Y^*_{lm}(\Omega') \\
        &=\delta(\tau-\tau')\delta^{(d-1)}(\Omega,\Omega') \\
        &= \int \frac{d\omega}{2\pi}e^{i \omega (\tau-\tau')}\sum_{l,m}Y_{lm}(\Omega)Y^*_{lm}(\Omega')\,.
    \end{split}
\end{equation}
The second line going to the third is the completeness relation for the cylindrical harmonics. Comparing the first and third line implies
\begin{equation}
    g_l(\omega) = \frac{1}{\omega^2 + (l+\tfrac{d-2}{2})^2+ c_\sigma} \,,
\end{equation}
where we plugged in the value of $m_\sigma^2$. The two-point function is then 
\begin{equation}
\begin{split}
    G_\phi (x,x') &= \int \frac{d\omega}{2\pi}e^{i \omega (\tau-\tau')}\sum_{l,m} \frac{1}{\omega^2 + (l+\tfrac{d-2}{2})^2+ c_\sigma}Y_{lm}(\Omega)Y^*_{lm}(\Omega') \\
    &= \sum_{l,m} \frac{e^{-|\tau - \tau'| \sqrt{(l+\frac{d-2}{2})^2+ c_\sigma}}}{2\sqrt{(l+\frac{d-2}{2})^2+ c_\sigma}}Y_{lm}(\Omega)Y^*_{lm}(\Omega')\,.
\end{split}
\end{equation}
The $m$ sum over spherical harmonics can be performed using
\begin{equation}
    \sum_m Y_{lm}(\Omega) Y_{lm}^*(\Omega') = \frac{D_l}{\Omega_{d-1}} \frac{C_l^{(d/2-1)}(\cos(\theta))}{C_l^{(d/2-1)}(1)}\,,
\end{equation}
where $C_l^{(\nu)}$ are Gegenbauer polynomials, $\Omega_{d-1}$ is the volume of $S^{d-1}$, and $D_l$ is the degeneracy
\begin{equation}
    D_l = \frac{(2l+d-2)\Gamma(l+d-2)}{\Gamma(d-1)\Gamma(l+1)}\,.
\end{equation}
So we have (from now on we denote $|\tau - \tau'| \equiv \tau$)
\begin{equation}\label{eq:Fourieromegal}
\begin{split}
    G_\phi (x,x') &=C_\phi\sum_{l=0}^\infty \frac{e^{-\tau \omega_{\ell}}}{\omega_{\ell}}\left(\ell+\frac{d-2}{2}\right) C_{\ell}^{(d/2-1)}(\cos(\theta)), \quad \omega_\ell=\sqrt{\left(\ell+\frac{d-2}{2}\right)^2+ c_\sigma}.
\end{split}
\end{equation}
where we plugged in $C_\phi$ from \ref{eq:phi-normalization}. Note that the light-light OPE channel analyzed in the previous section is not directly accessible from the above cylindrical harmonic decomposition of the correlator. This is because the sum over $\ell$ is not uniformly convergent as $\tau \to 0$. One must sum over all $\ell$ to reproduce the short-distance singularity of the correlator.

\bigskip

We will also need the two-point functions of light charged operators, which at leading order in the large-$N$ saddle point are given by 
\begin{equation}
\begin{split}
     \langle \bar{\mathcal{Z}}(\tau) \mathcal{Z}(0) \rangle &= N v^2 e^{-\mu \tau}, \qquad \langle \mathcal{Z}(\tau) \bar{\mathcal{Z}}(0)  \rangle = N v^2 e^{\mu \tau} .
\end{split}
\end{equation}
We expect the sum of the light charged two-point functions to correspond to the previously discussed ``charged contribution'' to the singlet-projected two-point function in a heavy state: 
\begin{equation}\label{eq:G-charged-chem-pot}
    \begin{split}
      G^{\text{ch}}(\tau) &=  \frac{1}{N}( \langle \phi_1 (\tau)\phi_1 (0) \rangle + \langle \phi_2 (\tau)\phi_2 (0) \rangle) \\
      &=  \frac{1}{N}(\langle \bar{\mathcal{Z}}(\tau) \mathcal{Z}(0) \rangle + \langle \mathcal{Z}(\tau) \bar{\mathcal{Z}}(0)  \rangle) \\
      &= \frac{(d-2)C_\phi \hat{j}}{\alpha} \cosh(\alpha\tau)
    \end{split}
\end{equation}
where we used Eq. \ref{eq:vsq-saddle} and the fact that $\mu = \alpha$ at the saddle.

\subsection{Equivalence to the flat-space result} \label{sec:equivalence-to-flat-space}
Here we show the equivalence of the above cylinder calculation with the flat-space correlator in the previous section. We map the flat-space singlet-projected HHLL correlator in Eq. \ref{eq:singlet-flat-space} onto the cylinder $\mathbb{R}^d \to \mathbb{R} \times S^{d-1}$. 
The flat metric can be expressed in terms of the cylinder variables as 
\begin{equation}
    ds^2_{\text{flat}} = e^{2 \tau} \left(d\tau^2 + d\Omega_{d-1}^2\right)\, .
\end{equation}
Note that performing this mapping on the saddle of the $\sigma$ field (Eq. \ref{eq:sigma-saddle}) reduces the $\sigma$ one-point function to a constant:
\begin{equation}
    \sigma_* = c_\sigma\, ,
\end{equation}
in line with our homogeneous saddle point ansatz in Eq. \ref{eq:cylinder-saddle}. Sending the insertion points $x_1$ and $x_2$ of the heavy operators to $\tau_{1,2} \to \mp \infty$, we can reinterpret the original 4-point correlator as a 2-point function in the heavy state:
\begin{equation} \label{eq:cylinder-correlator}
    \langle \bar{\mathcal{Z}}^j | \phi_k (\tau_3 , \theta) \phi_l(\tau_4,0) | \mathcal{Z}^j \rangle = e^{\Delta_\phi (\tau_3 + \tau_4)} \lim_{x_{12} \to \infty} |x_{21}|^{2 \Delta_j} \langle \bar{\mathcal{Z}}^j (x_2) \phi_k (\tau_3 , \theta) \phi_l (\tau_4, 0) \mathcal{Z}^j(x_1) \rangle
\end{equation}
where we have introduced $\theta$ measuring the angular separation between $x_3$ and $x_4$ on the sphere, and the exponential in front is the Weyl scaling factor corresponding to the fields $\phi_k$ and $\phi_l$. In the cylinder coordinates and the limit $\tau_{1,2} \to \mp \infty$, the distances and cross-ratios become 
\begin{equation}
\begin{gathered} \label{eq:cylinder-cross-ratios}
    |x_{34}|^2 = 2e^{\tau_3 + \tau_4}
    \left[
        \cosh\left(\tau_3 - \tau_4\right)
        - \cos\theta
    \right]
    \\[1em]
    \begin{aligned}
        u &= 2 e^{\tau_4 - \tau_3}
        \left[
            \cosh\left(\tau_3 - \tau_4\right)
            - \cos\theta
        \right],
        \qquad
        v = e^{2(\tau_4 - \tau_3)}.
    \end{aligned}
\end{gathered}
\end{equation}
The contribution of neutral operators to $\frac{f_S(u,v)}{|x_{12}|^{2\Delta_j} |x_{34}|^{d-2}}$ comes from 

$\langle \mathcal{Z}^j(x_1) \bar{\mathcal{Z}}^j (x_2) \phi_3 (x_3) \phi_3 (x_4) \rangle$ $= \frac{F(u,v)}{|x_{12}|^{2\Delta_j} |x_{34}|^{d-2}}$ and becomes in this limit 
\begin{equation} \label{eq:4-pt-function-cylinder}
\begin{aligned}
\langle \bar{\mathcal{Z}}^j | \phi_3(\tau_3,\theta)\phi_3(\tau_4,0)|\mathcal{Z}^j\rangle &= \Bigg[ \frac{1}{ \left( 4\sinh^2\left(\frac{\tau_{34}}{2}\right) +4\sin^2\frac{\theta}{2} \right)^{\frac{d}{2}-1}} \\
& - \int_0^\infty dw\,\frac{J_1(w)}{ \left( 4\sinh^2\left( \frac{1}{2}\sqrt{\frac{w^2}{c_\sigma} +\tau_{34}^2}\right)+4\sin^2\frac{\theta}{2}\right)^{\frac{d}{2}-1}}\Bigg]\,, 
\end{aligned}
\end{equation}
where $\tau_{34} = \tau_3 - \tau_4$. 

We can show that $G_\phi (x,x')$ in Eq. \ref{eq:Fourieromegal} is equivalent to $F(u,v)$ mapped to the cylinder in Eq. \ref{eq:4-pt-function-cylinder}, starting with the identity
\begin{equation}
    \frac{e^{-\tau \sqrt{a^2 + c}}}{\sqrt{a^2+c}} = \frac{e^{-a \tau}}{a} -\frac{1}{a}\int_0^\infty dw J_1 (w) e^{-a \sqrt{\tau^2 + w^2/c}}\,.
\end{equation}
After simplification this yields
\begin{equation}
\begin{split}
    \frac{1}{C_\phi}G_\phi (x,x') &=\sum_{l=0}^\infty e^{-\tau \left(l+\frac{d-2}{2}\right)}C_l^{(d/2-1)}(\cos(\theta))\\
    &- \int_0^\infty dw J_1(w) \sum_{l=0}^\infty  e^{-(l+\frac{d-2}{2})\sqrt{\tau^2+\frac{w^2}{c_\sigma}}}C_l^{(d/2-1)}(\cos(\theta)) \,.
\end{split}
\end{equation}
Using the generating function for Gegenbauer polynomials,
\begin{equation}
    \frac{1}{(1-2xt+t^2)^\alpha} = \sum_{l=0}^\infty C_l^{(\alpha)}(x) t^l\,,
\end{equation}
we can perform the sum over $l$, giving
\begin{equation}
\begin{split}\label{eq:Green-function-cylinder}
    &\frac{1}{C_\phi}G_\phi (x,x') \\
    &=\frac{e^{-\tau(d-2)/2}}{(1-2 e^{-\tau}\cos\theta+e^{-2\tau})^{d/2-1}}- \int_0^\infty dw \frac{J_1(w) e^{-(\frac{d-2}{2})\sqrt{\tau^2+w^2/c_\sigma}}}{\left(1-2e^{-\sqrt{\tau^2+w^2/c_\sigma}}\cos\theta+e^{-2\sqrt{\tau^2+w^2/c_\sigma}}\right)^{d/2 -1}} \\
    &= \frac{1}{(4\sinh^2(\frac{\tau}{2})+4\sin^2(\frac{\theta}{2}))^{d/2-1}}-\int_0^\infty dw \frac{J_1 (w)}{\left(4\sinh^2(\frac{1}{2}\sqrt{\tau^2+\frac{w^2}{c_\sigma}}) + 4\sin^2(\frac{\theta}{2})\right)^{d/2-1}}
\end{split}
\end{equation}
which precisely matches Eq. \ref{eq:4-pt-function-cylinder}. Thus we have shown that the complicated looking expression of \ref{eq:4-pt-function-cylinder} is in fact just the free scalar propagator of mass $m_\sigma^2 = \frac{(d-2)^2}{4} + c_\sigma$.

\bigskip

Similarly, mapping the contribution involving $F^\text{ch}(u,v)$ to the cylinder gives
\begin{equation}
         \frac{F^\text{ch}(u,v)}{|x_{12}|^{2\Delta_j} |x_{34}|^{d-2}}\to\frac{\frac{d}{2}-1}{\alpha} 2\hat{j} \cosh \left( \alpha \tau_{43} \right)\,.
\end{equation}
This matches $G^\text{ch}(\tau)$ in Eq. \ref{eq:G-charged-chem-pot} after normalizing the light charged fields to unity. 
\subsection{The eikonal/Regge limit}\label{subs3a}
In the eikonal/Regge limit, frequency and spatial momentum become large while their ratio is held fixed,
\begin{equation}
    \omega,k\gg1,\qquad
   \frac{\omega}{k}=\text{fixed}\,.
    \label{eq:milne}
\end{equation}
On the unit Lorentzian cylinder, a null ray reaches the antipodal point after a time $\pi$. We therefore consider the correlator in the vicinity of this configuration, corresponding to the Regge limit on a Lorentzian sheet.
To approach this point, we first Wick rotate to Lorentzian time $\tau\to\ii t+\epsilon$ and shift
\begin{equation}
t\to\pi+x^0\,,\qquad\theta\to\pi+\varphi\,,
\end{equation}
so that the small quantities are $x^0$ and $\varphi$. We only consider the neutral correlator from now on. The charged contribution Eq. \ref{eq:G-charged-chem-pot} has no angular dependence; only the $\ell=0$ mode is present, which does not contribute at large $k$. 

The Wick-rotated, shifted neutral correlator \ref{eq:Fourieromegal} is given by 
\begin{equation}\label{eq:G-shift-position}
    G_+^{\mathrm{sh}} (x^0, \varphi) = C_\phi \sum_{\ell=0}^\infty \frac{\ell + \frac{d-2}{2}}{\omega_\ell} e^{-i x^0 \omega_\ell} C_\ell^{\frac{d}{2}-1}(\cos \varphi) e^{-i\pi\Delta_\phi} e^{-i\pi \delta_\ell}\,,
\end{equation}
where the $``+$'' subscript denotes the greater Wightman function, as selected by the Wick rotation prescription $\tau\to\ii t+\epsilon$. The residual $e^{-\ii\pi\delta_{\ell}}$ represents the effect of the background, with
\begin{equation}
\delta_\ell\equiv \sqrt{c_\sigma+\left(\ell+\frac{d-2}{2}\right)^2}\,-\left(\ell+\frac{d-2}{2}\right)\,.
\end{equation}
The Fourier transform is given by
\begin{equation} \label{eq:wightman-full-fourier}
    G_+^{\mathrm{sh}}(\omega, k) = \frac{\pi}{\sqrt{k^2+c_\sigma}} \delta(\omega - \sqrt{k^2+c_\sigma}) e^{-i\pi \Delta_\phi} e^{-i\pi (\sqrt{k^2+c_\sigma}-k)}\, 
\end{equation}
where we are working in the shifted momentum coordinate $k$:
\begin{equation}
     k = \ell + \frac{d-2}{2}.
\end{equation}
The correlator in this limit is given by
\begin{equation}\label{eq:FourierRegge}
    G_{+,\mathrm{Regge}}^{\mathrm{sh}}(\omega,k)\simeq \frac{\pi}{k}\delta(\omega-k)e^{-i\pi\Delta_\phi}\exp\left(-\frac{i\pi c_\sigma}{2\omega}\right).
\end{equation}
We identify the last factor on the RHS as the Regge phase which multiplies the free part of the correlator
\begin{equation}\label{eq:deltaRdef}
    \delta_R(\omega)=-\frac{\pi c_\sigma}{2\omega}.
\end{equation}
Note that the form Eq. \ref{eq:FourierRegge} of the Regge limit assumes that $c_\sigma$ scales as
\begin{equation}\label{eq:regge-csig-scaling}
    c_\sigma \sim k \ll k^2
\end{equation}
since we retain terms like $c_\sigma/k$ and expand in small $c_\sigma/k^2$.

\subsubsection{Position space: OPE content in Milne variables}\label{subsub:position}
In this section, we derive the impact parameter representation of the position-space correlator in the Regge limit. Throughout we will assume $c_\sigma$ is large, scaling as $c_\sigma \sim k \ll k^2$. The goal is to understand how CFT data reorganizes in this limit. To this end, we introduce Milne coordinates\footnote{Here we chose to use $(\kappa,\rho)$ instead of the standard notation $(\sigma,\rho)$ for the Milne variables, to avoid confusion with the $\sigma$-field.} $(\kappa,\rho)$ on the future wedge of the tangent space at the antipodal point:
\begin{equation}\label{eq:posmilne}
x= \kappa \big(\cosh\rho,\ \sinh\rho\,\hat n\big), \quad \hat{n} \in S^{d-2}. 
\end{equation}
In terms of the Milne variables, the Regge limit corresponds to $\kappa\ll 1$, and $\rho=\text{fixed}$. 
Since we already took the Regge limit in momentum space in the previous section, our goal is to manipulate our result so in position space it takes the standard form used in Regge theory \cite{Costa:2012cb}
\begin{equation}\label{eq:genericRegge}
\mathcal{A}(\kappa,\rho)\simeq\int_{-\infty}^{\infty}d\nu\;\alpha(\nu)\,\kappa^{1-J(\nu)}\,\Omega_{i\nu}(\rho)\,.
\end{equation}
Here $J(\nu)$ is the leading Regge trajectory, related to analytically continued operator dimensions through $\nu^2 + (\Delta(J(\nu))- \frac{d}{2})^2 = 0$, and $\alpha(\nu)$ is the corresponding residue function, which encodes the OPE coefficients of exchanged operators. Meanwhile, $\Omega_{i \nu} (\rho)$ is an eigenfunction of the $H^{d-1}$ laplacian, given by\footnote{The normalization here differs from that of \cite{Costa:2012cb,Kulaxizi:2018dxo}.}  
\begin{equation}
\begin{split}
-\nabla^2_{H^{d-1}}\Omega_{i\nu}(\rho)&=\big((\tfrac{d}{2}-1)^2+\nu^2\big)\,\Omega_{i\nu}(\rho)\,,\quad\text{with}\quad \Omega_{i\nu}(0)=1 .
\end{split}
\end{equation}
Explicitly, $\Omega_{i \nu} (\rho)$ takes the form
\begin{equation}\label{eq:Omegadef}
    \Omega_{i\nu}(\rho) = \, _2F_1\left(\frac{d}{2}-1+i \nu,\frac{d}{2}-1-i \nu  ;\frac{d-1}{2};-\sinh
   ^2\left(\frac{\rho }{2}\right)\right).
\end{equation}
We start by writing the Fourier transform of $G_{+,\mathrm{Regge}}^{\mathrm{sh}}(\omega,k)$, which we denote $G^{\rm sh}_+(x)$. In Eq.~\ref{eq:G-shift-position} we use the Mehler--Heine formula for the Gegenbauer polynomials as $\ell\to\infty$ with $\ell\varphi$ fixed. Replacing the sum over $\ell$ by an integral then gives the flat-space Fourier representation
\begin{equation}\label{eq:FTRegge}
G^{\rm sh}_+(x)\simeq\int\frac{d^dp}{(2\pi)^d}\,e^{-i(\omega x^0-\vec p\cdot\vec x)}\,G^{0}_+(\omega,k)\,e^{i\delta_R(\omega)}\,,\qquad G^0_+(\omega,k)\equiv \frac{\pi}{k}\delta(\omega-k)\,e^{-i\pi \Delta_\phi}.
\end{equation}
To manipulate Eq. \ref{eq:FTRegge} so it takes the form \eqref{eq:genericRegge}, we first rewrite the phase shift $e^{i\delta_R(\omega)}$ using a Mellin-Barnes transform 
\begin{equation}\label{eq:phaseshiftMB}
\mathrm{exp}\left[-\frac{i\pi c_\sigma}{2\omega}\right]=\int_{{\rm Re}J>1}\frac{dJ}{2\pi i}\;\Gamma(J-1)\,\Big(\frac{i\pi c_\sigma}{2}\Big)^{1-J}\,\omega^{J-1} \,.
\end{equation}
Interchanging the Mellin-Barnes and momentum integrals, we evaluate the momentum integral as
\begin{equation}\label{eq:FJresult}
\begin{split}
    &\int d\omega \  d^{d-1}k \ e^{-i \kappa (\omega\cosh\rho -k \cos\vartheta \sinh\rho)}\omega^{J-2}\delta(\omega-k)  \\
    &=\int d\Omega_{d-3}\int d\vartheta |\sin\vartheta|^{d-3} \int_0^\infty dk \ e^{- k (i\kappa)(\cosh\rho-\cos\vartheta \sinh\rho)}k^{J+d-4} \\
    &=\text{Vol}(S^{d-3}) \frac{\Gamma(J+d-3)}{(i \kappa)^{J+d-3}} \int_0^\pi d\vartheta\frac{(\sin\vartheta)^{d-3}}{(\cosh\rho - \cos\vartheta \sinh\rho)^{J+d-3}} . \\
\end{split}
\end{equation}
In going from the second to third line we used the fact that we must take $\kappa\to\kappa-i\epsilon$, which is inherited from taking $x^0\to x^0-i\epsilon$ in the definition of the Wightman function, so $\rm{Re}(i\kappa) > 0$ and the integral is convergent. The angular integral evaluates to a hypergeometric function, 
\begin{equation}
    \begin{split}
        &\int_0^\pi d\vartheta\frac{(\sin\vartheta)^{d-3}}{(\cosh\rho - \cos\vartheta \sinh\rho)^{J+d-3}}\\
        &= \frac{1}{(\cosh^2(\frac{\rho}{2}))^{J+d-3}} \int_0^\pi d\vartheta \frac{(\sin\vartheta)^{d-3}}{(1+\tanh^2(\frac{\rho}{2}) - 2\cos\vartheta \tanh(\frac{\rho}{2}))^{J+d-3}} \\
        &= \frac{\Gamma(\frac d 2 -1)\Gamma(\frac12) }{\Gamma(\frac{d-1}{2}) (\cosh^2(\frac{\rho}{2}))^{J+d-3}} {}_2 F_1 (J+d-3,J-1+\tfrac{d-1}{2}, \tfrac{d-1}{2}, \tanh^2(\tfrac{\rho}{2}))  \\
        &= \frac{\text{Vol}(S^{d-2})}{\text{Vol}(S^{d-3})} {}_2 F_1 (J+d-3,1-J, \tfrac{d-1}{2}, -\sinh^2(\tfrac{\rho}{2})) 
    \end{split}
\end{equation}
where we used 3.665-2 of \cite{Gradshteyn:1943cpj} to evaluate the integral, and the Pfaffian transformation to rewrite the hypergeometric in the last line. We recognize the hypergeometric above as the $H^{d-1}$ harmonic function written in Eq. \ref{eq:Omegadef}, with $i\nu = J - \frac{4-d}{2}$. 

\begin{figure}[h!]
\centering
\begin{tikzpicture}[scale=1.7,>=stealth]
\draw[->] (-3.4,0) -- (2.4,0) node[right] {${\rm Re}\,J$};
\draw[->] (0,-1.3) -- (0,1.4) node[above] {${\rm Im}\,J$};
\draw[dashed,thick,->] (1.5,-1.2) -- (1.5,1.2);
\node[above right] at (1.5,1.0) {${\rm Re}\,J>1$};
\draw[very thick,blue,->] (0.25,-1.2) -- (0.25,1.2);
\node[blue,above left] at (0.05,1.0) {${\rm Re}\,J=J_0$};
\draw[->,gray] (1.45,0.55) -- (0.32,0.55);
\foreach \x in {1,0,-1,-2,-3} {\node at (\x,0) {$\times$};}
\node[below] at (1,-0.24) {\small $1$};
\node[below left] at (0,-0.04) {\small $0$};
\node[below] at (-1,-0.08) {\small $-1$};
\node[below] at (-2,-0.08) {\small $-2$};
\foreach \x in {-0.5,-1.5,-2.5} {\draw (\x,0) circle (0.05);}
\node[above] at (-0.5,0.06) {\small $3-d$};
\draw[red,thick,->] (1,0) ++(0.22,0) arc (0:350:0.22);
\node[red,below] at (1,-0.5) {\small identity};
\end{tikzpicture}
\caption{The $J$-plane of \eqref{eq:MB}, drawn for $3<d<4$. The symbols $\times$ mark the poles of $\Gamma(J-1)$ at $J=1-m$ (analytic family), and $\circ$ those of $\Gamma(J+d-3)$ at $J=3-d-m$ (the non-analytic family). The Mellin--Barnes contour runs parallel to the imaginary axis. Shifting it from ${\rm Re}\,J>1$ (dashed) to the principal series ${\rm Re}\,J=J_0=\frac{4-d}{2}$ (solid) crosses the pole at $J=1$, which gives the identity.}
\label{fig:Jcontour}
\end{figure}
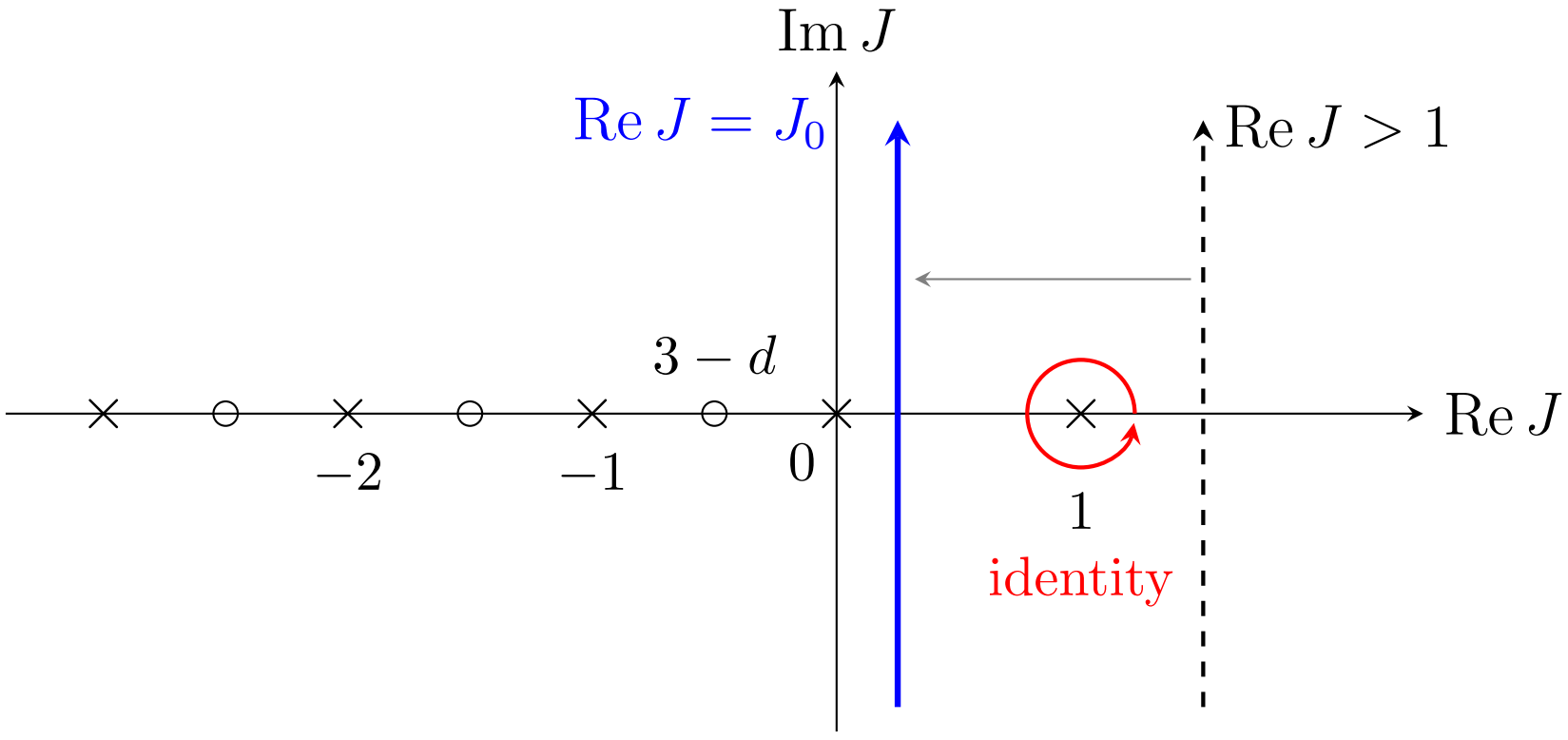

We can then express the position space correlator \eqref{eq:FTRegge} as 
\begin{equation}\label{eq:Gfinal}
\begin{split}
G^{\rm sh}_+(x)&\simeq\frac{\mathcal{C}_d}{(i\kappa)^{d-2}}\int_{{\rm Re}J>1}\frac{dJ}{2\pi i}\;\Gamma(J-1)\,\Gamma(J+d-3)\,e^{i\pi(1-J)}\Big(\frac{\pi c_\sigma\kappa}{2}\Big)^{1-J}\,\Omega_{J-J_0}(\rho)\,,\\
\end{split}
\end{equation}
where we have set
\begin{equation}
\mathcal{C}_d\equiv\frac{\pi\,{\rm Vol}(S^{d-2})}{(2\pi)^d}\,e^{-i\pi\Delta_\phi}\,, \qquad  J_0\equiv\frac{4-d}{2}\,. 
\end{equation}
Note that $\kappa\to\kappa-i\epsilon$ fixes the branch of the powers of $i\kappa$, so that $(i\kappa)^s=e^{i\pi s/2}\kappa^s$. We isolate the ``interacting" part of Eq. \ref{eq:Gfinal} by dividing by the free correlator ($c_\sigma=0$), which gives
\begin{equation}\label{eq:MB}
\begin{split}
    \mathcal{A}(\kappa,\rho)&\equiv\frac{G^{\rm sh}_+}{G^{\rm sh}_+\big|_{c_\sigma=0}}\\
    &\simeq\int_{\mathrm{Re}J>1}\frac{dJ}{2\pi i}\;\frac{\Gamma(J-1)\,\Gamma(J+d-3)}{\Gamma(d-2)}\;e^{i\pi(1-J)}\Big(\frac{\pi c_\sigma\kappa}{2}\Big)^{1-J}\;\Omega_{J-J_0}(\rho)\,.
\end{split}
\end{equation}
The final steps to bring $\mathcal{A}(\kappa,\rho)$ to the form in Eq. \ref{eq:genericRegge} are to shift the contour from ${\rm Re}\,J>1$ to ${\rm Re}\,J=J_0$ (Fig. \ref{fig:Jcontour}), and reparametrize the integrand using\footnote{ 
In a generic interacting theory, the impact parameter representation of the correlator includes two integrations;  over complex spin and conformal dimension. Here, the representation simplified drastically due to the $\delta$-function of the momentum space free propagator. As a result, the spin (the power of $\kappa$) and the dimension (the index of the harmonic function) are directly related and the Regge trajectory is not fixed by a contour integration over the spin.}
\begin{equation}\label{eq:Jnu}
J(\nu)=J_0+i\nu\,,\qquad \nu\in\mathbb{R}\, .
\end{equation}
Because we always have $2<d<4$, the constant $J_0 $ is between 0 and 1, so the shift in the contour only picks up the contribution from a single pole at $J=1$. This is associated with the identity since the residue is 1. 

Then, with the reparametrization in Eq. \ref{eq:Jnu}, Eq. \ref{eq:MB} reduces to the standard impact-parameter form of the Regge limit,
\begin{equation}\label{eq:Omegarep}
\begin{split}
\mathcal{A}(\kappa,\rho)&\simeq\,1
+\int_{-\infty}^{\infty}\frac{d\nu}{2\pi}\; \alpha(\nu) \kappa^{1-J(\nu)}\,\Omega_{i\nu}(\rho)\,\\
\alpha(\nu)&=\frac{\Gamma(J(\nu)-1)\,\Gamma(J(\nu)+d-3)}{\Gamma(d-2)}\,e^{i\pi(1-J(\nu))}\Big(\frac{\pi c_\sigma}{2}\Big)^{1-J(\nu)}\\ J(\nu)&=J_0+i\nu .
\end{split}
\end{equation}
We now analyze this expression. To the order of our approximation, there is a single Regge trajectory $J(\nu) = J_0 + i\nu$, together with its shadow $J(\nu) = J_0 - i\nu$, which follows from the evenness of the harmonic function $\Omega_{-i\nu} = \Omega_{i\nu}$. We can immediately read off the Regge intercept:
\begin{equation}\label{eq:regge-intercept}
    J(0) = J_0 = \frac{4-d}{2}.
\end{equation}
This matches our expectation \cite{Li:2025knf}, since it is the point where the leading twist trajectory $\tau = d-2+O(1/N)$ intersects with its shadow at infinite $N$. That is, $d-2 +J = d-(d-2+J)$ fixes $J=J_0$. We note that for a typical correlator in a holographic theory, the Regge intercept can be read off from the dominant term in the Regge limit, since it appears in the power of $\kappa$ as
\begin{equation}\label{eq:saddle-point-holo}
    \lim_{\substack{\kappa \to 0 \\ \rho \text{ fixed}}}\mathcal{A}^\text{holographic}(\kappa,\rho) \sim \kappa^{1-J(0)} f(\rho).
\end{equation}
But we do not expect the Regge intercept to appear in this form for our correlator. Eq. \ref{eq:saddle-point-holo}, which holds up to powers of $\log{1/\kappa}$, comes from a saddle point of the $\nu$-integral at $\nu=0$, where $J(\nu)$ has a maximum along the real axis, {\it i.e.}, $J'(0)=0$ and $J''(0)<0$. Our Regge trajectory is linear, $J(\nu) = J_0 + i\nu$, with $J'(0)=i$, so there is no stationary point and the small $\kappa$ limit corresponds to a highly oscillatory integral:
\begin{equation}
    \begin{split}
        \mathcal{A}^\text{holographic}(\kappa,\rho) &\simeq \kappa^{1-J(0)}\int_{-\infty}^{\infty}\frac{d\nu}{2\pi}\; \alpha(\nu)  e^{\frac{J''(0)\nu^2}{2} \log(1/\kappa)}\,\Omega_{i\nu}(\rho) \\
        \mathcal{A}(\kappa,\rho) &\simeq 1
+\kappa^{1-J(0)}\int_{-\infty}^{\infty}\frac{d\nu}{2\pi}\; \alpha(\nu)\, e^{i \nu \log(1/\kappa)} \Omega_{i\nu}(\rho).
    \end{split}
\end{equation}
Indeed, we can obtain an explicit expression for $\mathcal{A}(\kappa,\rho)-1$ in powers of small $\kappa$ and see that the leading nontrivial power of $\kappa$ is not given by $1-J(0)$. Starting from Eq. \ref{eq:Gfinal}, we close the contour on the left. This gives a sum over two families of poles: one from $\Gamma(J-1)$, and one from $\Gamma(J+d-3)$, leading to
\begin{equation}\label{eq:twoseries}
\begin{split}
\mathcal{A}(\kappa,\rho)&=\sum_{m=0}^\infty\frac{\Gamma(d-2-m)}{\Gamma(d-2)\,m!}\,\Big(\frac{\pi c_\sigma\kappa}{2}\Big)^m\,\Omega_{m-(\frac{d}{2}-1)}(\rho)\\
&+e^{i\pi(d-2)}\sum_{m=0}^\infty\frac{\Gamma(2-d-m)}{\Gamma(d-2)\,m!}\,\Big(\frac{\pi c_\sigma\kappa}{2}\Big)^{d-2+m}\,\Omega_{m+\frac{d}{2}-1}(\rho)\,.
\end{split}
\end{equation}
Recall that Eq.\eqref{eq:twoseries}, was obtained for
$1\ll c_\sigma\sim k\sim 1/\kappa$, i.e.\ for large $c_\sigma$ and small $\kappa$
with $c_\sigma\kappa$ fixed, where all its terms are of the same order. Subsequently taking $c_\sigma\kappa\to0$, the dominant term after subtracting the identity contribution, is
\begin{equation}\label{eq:leading}
\mathcal{A}(\kappa,\rho)-1\simeq
\begin{cases}
\dfrac{\pi c_\sigma}{2(d-3)}\,\kappa\,\Omega_{1-(\frac{d}{2}-1)}(\rho)\,, & d>3\qquad(J=0)\,,\\[10pt]
e^{i\pi(d-2)}\dfrac{\Gamma(2-d)}{\Gamma(d-2)}\Big(\dfrac{\pi c_\sigma\kappa}{2}\Big)^{d-2}\,, & d<3\qquad\big(J=3-d, \quad 1 \ll c_\sigma \ll \frac{1}{\kappa}\big)\,.
\end{cases}
\end{equation}
Examining \eqref{eq:twoseries} more closely, we see the first family is analytic in $c_\sigma$, and comes from expanding the phase $e^{i\delta_R}$. The second family, for generic non-integer dimension $d$ is non-analytic. It comes from the region $k\sim c_\sigma$, where the phase is of order one; this region lies inside the eikonal window when $c_\sigma\gg1$. While for non-integer $d$ the two families are distinct, for integer $d$ their poles collide and produce logarithms. We describe this in more detail below. 

\bigskip

To understand the operator content in our Regge trajectories, we note that conformal blocks associated with operators of dimension $\Delta$ and spin $J$ take the following form in the Regge limit \cite{Kulaxizi:2017ixa}
\begin{equation}\label{eq:conformalblockRegge}
\begin{split}
g_{\Delta,J}^{(d)}\simeq c_{\Delta,J} \kappa^{1-J}\, \Pi_{\Delta-1;d-1} (\rho).
\end{split}
\end{equation}
Here $\Pi_{\Delta-1;d-1}(\rho)$ is the hyperbolic space propagator\footnote{Hyperbolic space propagators satisfy
\begin{equation}
\left[-\nabla^2_{H^{d-1}}+\left(\Delta-1\right)(\Delta-d+1)\right]\Pi_{\Delta-1;d-1}(\rho)=\delta^{d-1}(\rho)\,.
\end{equation}
}, defined as
\begin{equation}\label{eq:HyperPropdef}
\Pi_{\Delta-1;d-1}(\rho)\equiv\frac{\pi ^{1-\frac{d}{2}} \Gamma (\Delta -1) }{2 \Gamma \left(-\frac{d}{2}+\Delta +1\right)} \,e^{-(\Delta -1) \rho} \, _2F_1\left(\frac{d}{2}-1,\Delta -1;-\frac{d}{2}+\Delta +1;e^{-2 \rho}\right)\,.
\end{equation}
The hyperbolic space propagator has a simple relationship to the $\Omega_{i\nu}(\rho)$ harmonic functions\footnote{Note that the combination of hyperbolic propagators in Eq. \ref{eq:Omegadecomp} is such that the harmonic function is regular at $\rho=0$ (whilst each hyperbolic propagator is singular at $\rho=0$).}:
\begin{equation}\label{eq:Omegadecomp}
\begin{split}
\Omega_{i\nu}(\rho)&=b_{i\nu}\Big[\Pi_{\Delta_\phi-i\nu;d-1}(\rho)-\Pi_{\Delta_\phi+i\nu;d-1}(\rho)\Big]\,, \quad b_{i\nu}=\frac{2\pi^{\Delta_\phi}\,\Gamma(d-2)\,\Gamma(i\nu)\,\Gamma(1-i\nu)}{\Gamma(\Delta_\phi)\,\Gamma(\Delta_\phi+i\nu)\,\Gamma(\Delta_\phi-i\nu)}\,.
\end{split}
\end{equation}
Using Eqs. \ref{eq:Omegadecomp} and \ref{eq:conformalblockRegge}, we can decompose the families of residues \eqref{eq:twoseries} into points in the $(\Delta, J)$ plane that sample the pair of shadow-related Regge trajectories $\Delta = 2-J$ and $\Delta = d-2+J$. Explicitly, we have
\begin{equation}\label{eq:labels1}
\begin{array}{lll}
\text{first family:} &J=1-m\, , &\Delta\in\{1+m,\;d-1-m\} = \{2-J,d-2+J \}\,\\
\text{second family:  } &J=3-d-m\,, \quad &\Delta\in\{1-m,\;d-1+m\} = \{d-2+J,2-J \} \,\\
\end{array}.
\end{equation}
The weakly broken higher-spin singlet currents $\mathcal{J}^{(\ell)}_S$ lie on the constant twist trajectory $\Delta = d-2+J$, while the $\sigma$ operator lies on the shadow trajectory. In other words, we have recovered the leading-twist singlet-sector trajectory and its shadow for the infinite $N$ critical $O(N)$ model. 

\bigskip

As a consistency check, we can read off the OPE coefficient corresponding to the exchanged $\sigma$ field. Using the relation between the cross ratios and Milne coordinates in the vicinity of the antipodal point,
\begin{equation}
    u \simeq -\kappa^2\,,\qquad
    1-v \simeq 2i\kappa\cosh\rho\,,\qquad
    \log v \to \log v - 2\pi i\,,
\end{equation}
we find that the twist-2 scalar conformal block behaves as
\begin{equation}
    g_{2,0}^{(d)}(u,v)
    \underset{\rho\gg 1}{\simeq}
    \frac{2\pi i u}{1-v}
    \simeq -2\pi\kappa e^{-\rho}\,.
\end{equation}
Matching this to the large-$\rho$ asymptotics of Eq.~\eqref{eq:conformalblockRegge} fixes the normalization
\begin{equation}
    c_{2,0} = -4\pi^{d/2}\Gamma\left(3-\frac{d}{2}\right)\,.
\end{equation}
Then, using Eqs.~\eqref{eq:twoseries} and 
\eqref{eq:Omegadecomp}, we can read off the candidate OPE coefficient product
\begin{equation}
\lambda_{\phi\phi\sigma}\lambda_{\bar{\mathcal{Z}}^j\mathcal{Z}^j \sigma}
    = -\frac{\pi^{d/2}\Gamma\left(2-\frac{d}{2}\right)}
    {c_{2,0}}c_\sigma
    = \frac{c_\sigma}{2(4-d)}\,,
\end{equation}
which precisely matches the result obtained in Eq.~\eqref{eq:sigmaOPE}. However, we cannot recover the OPE coefficients of the weakly broken higher spin currents. This is because their leading contribution at large
$c_\sigma$ comes from the charged operators, and $G^{\rm ch}(\omega,k)$ drops out
in the combined large-$c_\sigma$ Regge limit we consider.\footnote{The neutral correlator also contains current exchanges, with coefficients of order $c_\sigma^{(d-2)/2}$ at fixed spin. These are not visible either: at fixed
$c_\sigma\kappa$ a term $\kappa^{1-J}$ always appears with $c_\sigma^{1-J}$, which does not match this scaling at $J=2,4,\dots$. For the $\sigma$-field, at $J=0$, the two scalings agree.}

\bigskip

Finally, let us comment on $d=3$. Here the poles of the two families collide and the double poles produce $\log(c_\sigma\kappa)$ terms. This does not modify the underlying Regge trajectories, but we can no longer distinguish the two families of operators based on their Regge scaling.

\section{Discussion}

In this work we examined the OPE decomposition of large-charge HHLL correlation functions in the critical $O(N)$ vector model. We analyzed the charge dependence of OPE coefficients for $O(N)$-singlet operators exchanged in the light-light channel. For leading twist operators, we obtained OPE coefficients \eqref{eq:ope-large-small-jhat} from the lightcone limit, which interpolate between small- and large-charge regimes. In Sec. \ref{ssec:higher-twist} we considered higher-twist operators, observing a reorganization of OPE data analogous to that of the thermal $O(N)$ vector model. That is, an infinite tower of higher-twist OPE data contributes at leading order in large $N$ due to the reciprocal large-$N$ scaling of $\lambda_{HHO}$ and $\lambda_{LLO}$ coefficients. Using a double-scaling limit in Eq. \ref{eq:double-scale-u-csig} we were able to compute a weighted sum of twist-$2n$ OPE coefficients. Furthermore, the simple form of $\lambda_{HH\sigma^n}$ at the large charge saddle enabled us to extract vacuum OPE coefficients for multi-$\sigma$ exchanges up to twist 6. The latter involved resolving mixing between $\sigma^3$ and $[\sigma \sigma]_{1,0}$ using mixing coefficients from \cite{Derkachov:1997gc, Derkachov:1998js}. In particular, we were able to compute new large-$N$ vacuum OPE data for the operator $\mathcal{O}_{\sigma^3} = \sigma^3 + \frac{\alpha_1}{N} [\sigma\sigma]_{1,0}+O(1/N)$ with two fundamental $O(N)$ scalar fields, given in Eq. \ref{eq:ope-double-twist}. 

\bigskip

In Sec. \ref{sec:finite-density}, we considered finite chemical potential on the Lorentzian cylinder, which is a more natural starting point to take the Regge limit. We took the light insertions to be at nearly antipodal points and considered the combined Regge and large-$c_\sigma$ limit, with $c_\sigma \sim k$. In momentum space, this limit reduced to a free, massless propagator multiplied by the phase $e^{i\delta_R (\omega)}$ in Eq. \ref{eq:deltaRdef}. In position space, the shifted propagator can be written in the standard form of conformal Regge theory \eqref{eq:Omegarep}. In this form, one can recover the Regge intercept \eqref{eq:regge-intercept} and Regge trajectories of the leading-twist singlet operators in the critical $O(N)$ model at $N=\infty$. 

\bigskip

A natural extension of this work is to go beyond the leading large-charge saddle and understand the interplay between large-charge and subleading large-$N$ effects on OPE data. It would also be interesting to study HHLL correlators involving $\sigma$ fields rather than the fundamental $O(N)$ scalars, and to investigate how the different dispersion relation of the $\sigma$ fluctuations manifests itself in the Regge limit. A further direction is to investigate an analogous modified Regge limit of large-charge HHLL correlators in supersymmetric theories, such as $\mathcal{N}=4$ SYM, where such correlators have recently been computed in \cite{Brown:2024yvt, Brown:2025cbz}.

\section*{Acknowledgments}
It is a pleasure to thank Simone Giombi, Parijat Dey, and Bo Sundborg for helpful discussions and correspondence. 
The work of E.H. and A.P. was supported in part by Taighde Éireann -- Research Ireland under Grants SFI-22/FFP-P/11444 and 22/EPSRC/3832.

\appendix

\section{Asymptotic expansion calculational details}\label{app:asymptotic-expansion}
In this appendix we collect the results for the asymptotic expansion of \ref{eq:I2-definition} for large and small $c_\sigma$. 

\textbf{Small $c_\sigma$} 

\bigskip

When $c_\sigma$ is small, so that
\begin{equation}
    \delta \sqrt{c_\sigma} \ll 1,
\end{equation}
we can roughly approximate $I_2(u,v)$ at small $u$ and small $c_\sigma$ by extending the lower limit of integration in \ref{eq:I2-definition} to zero and approximating the Bessel in its small-argument expansion $J_1(z) = \tfrac{1}{2}z + \dots$. We have
\begin{equation}
    \begin{split}
        I_2 (u,v) \simeq \frac{c_\sigma u^{d/2-1}}{2} \int_0^\infty dw \frac{w}{ \left[2 \sqrt{v} \cosh\left(\frac{1}{2}\sqrt{4 w^2+ \log(v)^2} \right) -v-1\right]^{\frac{d}{2}-1}}
    \end{split}
\end{equation}
Using the change of variables
\begin{equation}
    \begin{split}
        k &= \sqrt{v}\exp(\sqrt{w^2 + \tfrac{1}{4}\log^2(v)}) 
    \end{split}
\end{equation}
it becomes (assuming $v<1$)
\begin{equation}
    I_2 \simeq  \frac{c_\sigma u^{d/2-1}}{2} \int_1^\infty dk \frac{k^{d/2-2} \log(\tfrac{k}{\sqrt{v}})}{(k-1)^{d/2-1}(k-v)^{d/2-1}}.
\end{equation}
Then taking $k\to1/k$ we have
\begin{equation}
\begin{split}
  I_2 &\simeq  \frac{c_\sigma u^{d/2-1}}{2} \int_0^1 dk \ k^{d/2-2} (1-k)^{-(d/2-1)} (1-k v)^{-(d/2-1)} (-\log(\sqrt{v})-\log(k))   \\
  &= - \frac{c_\sigma u^{d/2-1}}{2}\bigg[ \log(\sqrt{v}) \Gamma (2-\tfrac{d}{2}) \Gamma (\tfrac{d}{2}-1) {}_2 F_1(\mud,\mud,1,v) \\
  &+ \frac{\partial}{\partial b}\left(\frac{\Gamma (b) \Gamma \left(2-\frac{d}{2}\right)}{\Gamma \left(b-\frac{d}{2}+2\right)}{}_2 F_1(\mud,b,b-\tfrac{d}{2}+2,v)\right)\bigg\vert_{b=d/2-1} \bigg]
\end{split} \label{eq:I2-expression}
\end{equation}
where we used the Euler integral representation of the hypergeometric function:
\begin{equation}
    \frac{\Gamma(b)\Gamma(c-b)}{\Gamma(c)} {}_2 F_1 (a,b;c;z) = \int_0^1 dx \ x^{b-1}(1-x)^{c-b-1} (1-z x)^{-a}.
\end{equation}
We can write $I_2$ more compactly as 
\begin{equation} \label{eq:I2-expressionJ}
    I_2 \simeq \frac{c_\sigma}{2} u^{\frac{d}{2}-1} \left(- \frac{1}{2}\log v - \frac{\partial }{\partial b}\right) J(b, v)\bigg|_{b=d/2-1}\, ,
\end{equation}
where we have denoted 
\begin{equation}
\begin{split}
     J(b,v) &= \frac{\Gamma(b)\Gamma(2-\frac{d}{2})}{\Gamma(b - \frac{d}{2}+2)} {}_2F_1 \left(\frac d 2 -1 , b ; b - \frac d 2 + 2; v\right) \\
     &= C_1(b) F_b (1-v) + C_2 (1-v)^{3-d} G_b(1-v)\, .
\end{split}
\end{equation}
In the above we have used the connection formula 
\begin{equation}
    \begin{split} \label{eq:connection-formula}
        {}_2 F_1(a,b;c;z) &=\frac{\Gamma (c) (1-z)^{-a-b+c} \Gamma (a+b-c) \, _2F_1(c-a,c-b;-a-b+c+1;1-z)}{\Gamma (a) \Gamma (b)}\\
        &\qquad+\frac{\Gamma (c) \Gamma (-a-b+c) \,
   _2F_1(a,b;a+b-c+1;1-z)}{\Gamma (c-a) \Gamma (c-b)}
    \end{split}
\end{equation}
and denoted
\begin{equation}
    \begin{aligned} \label{eq:functions-F-G}
        F_b (1-v) &= {}_2F_1\left( \frac d2 -1, b; d-2 ; 1-v\right)\,\quad &&C_1(b) = \frac{\Gamma(b)\Gamma(3-d)}{\Gamma(b+3 -d)}\, , \\
        G_b(1-v) &= {}_2F_1 \left(b+3-d, 2 - \frac d2;4-d ; 1-v\right) \quad &&C_2 = \frac{\Gamma(2 - \frac d2) \Gamma(d-3) }{\Gamma(\frac d2 - 1)}
    \end{aligned} .
\end{equation}
Notice that $C_2$ is independent of $b$. The hypergeometric functions $F_b (1-v)$ and $G_b(1-v)$ can alternatively be expressed using the Euler's transform ${}_2F_1 (a , b; c; z) = (1-z)^{c-a-b} {}_2F_1(c-a , c-b; c; z)$ as
\begin{equation}
    \begin{split}
        F_b(1-v) &= v^{d/2 -1 -b} {}_2F_1 ( \frac d2 -1, d-2 -b;d-2;1-v) \\
        G_b(1-v) &= v^{d/2 -1 -b} {}_2F_1 (1-b, 2 - \frac d2; 4- d; 1-v)
    \end{split}
\end{equation}
Their derivatives with respect to $b$ satisfy
\begin{equation}
    \begin{split}
        \frac{\partial }{\partial b} F_b (1-v)\Big|_{b = d/2 -1} &= - \log (v)  F_{d/2-1}(1-v) - \frac{\partial}{\partial c} {}_2 F_1 (\frac d2 -1 , c ; d-2; 1-v)\Big|_{c = d/2-1} \\
        \frac{\partial }{\partial b} G_b (1-v)\Big|_{b = d/2 -1} &= - \log (v)  G_{d/2-1}(1-v) \\
        &- \frac{\partial}{\partial c} {}_2 F_1 (c , 2-\frac d2; 4-d;1-v )\Big|_{c = 2-d/2} 
    \end{split}
\end{equation}
But looking at the original definitions of $F_b$ and $G_b$ in \eqref{eq:functions-F-G} we see that the derivatives on the right side are again just the derivatives of the $F_b$ and $G_b$ functions which are also on the left side. From that we get the result
\begin{equation}
    \begin{split}
        \frac{\partial }{\partial b} F_b (1-v)\Big|_{b = d/2 -1} &= - \frac{\log (v)}{2}  F_{d/2-1}(1-v)  \\ 
        \frac{\partial }{\partial b} G_b (1-v)\Big|_{b = d/2 -1} &= - \frac{\log (v)}{2}  G_{d/2-1}(1-v) \\ 
    \end{split}
\end{equation}
or, in other words, $(- \frac{1}{2}\log v - \frac{\partial}{\partial b} )F_b\big|_{b=d/2-1} = (- \frac{1}{2}\log v - \frac{\partial}{\partial b} )G_b\big|_{b=d/2-1} = 0$. Thus, the only term that survives in \eqref{eq:I2-expressionJ} is the one coming from the derivative of the prefactor $C_1(b)$ (note that $C_2$ doesn't depend on $b$). The final result for $I_2$ is therefore:
\begin{equation}
    \begin{split}
        I_2 &\simeq \frac{c_\sigma}{2}u^{d/2 -1} \left( - \frac{\partial}{\partial b} C_1(b)\Big|_{b = d/2-1} \right) {}_2 F_1 \left( \frac d2 -1 , \frac d2 -1; d-2 ; 1-v\right) \\
        &=c_\sigma u^{d/2 -1} \frac{\pi \Gamma(\frac d2 -1)^2}{4 \Gamma(d-2) \sin(\pi (\frac d2 -1))} {}_2 F_1 \left( \frac d2 -1 , \frac d2 -1; d-2 ; 1-v\right)
    \end{split}
\end{equation}

\textbf{Large $c_\sigma$} 

We now consider $I_2(u,v)$ in the large-$c_\sigma$ limit, so that
\begin{equation}
    \delta \sqrt{c_\sigma} \gg 1.
\end{equation}
Using the Bessel function's asymptotic form for a large argument
\begin{equation}
J_1(x)\underset{x\gg 1}{\simeq} \sqrt{2\over \pi x} \cos{\left(x-\frac{3\pi}{4}\right)},
\end{equation}
we can express $I_2(u,v)$ of Eq. \ref{eq:I2-definition} for large $c_\sigma$ as
\begin{equation}\label{eq:I2-largecs}
I_2(u,v)\underset{c_\sigma\gg 1}{\simeq} u^{d/2-1}  \frac{c_\sigma^{1/4}}{\sqrt{\pi}} \int_\delta^\infty dw \, \cos{\left(w\sqrt{c_\sigma}-\frac{3\pi}{4}\right)} g(w)
\end{equation}
where we set
\begin{equation}
g(w)\equiv \sqrt{ \frac{2}{w}}\, \frac{1}{\Bigl(2\sqrt v\cosh\sqrt{w^2+\frac{\log^2 v}{4}}-v-1\Bigr)^{d/2-1} }
\end{equation}
In the region of small $w$, for fixed $v>1$, $g(w)$ behaves as 
\begin{equation}\label{eq;intitwosmallw}
g(w)\simeq \sqrt{2}\, \left(\frac{\log(v)}{v-1}\right)^{d/2-1} w^{-d+3/2}
\end{equation}
On the other hand, for $w\gg 1$, 
\begin{equation}\label{eq:intitwolargew}
g(w) \underset{w\gg 1}{\simeq} \sqrt{2 \over w} v^{- \frac{d-2}{4}}  e^{-(d/2-1)w}
\end{equation}
leading to a convergent integral for $d>2$.
Therefore, the leading contribution to (\ref{eq:I2-largecs}) for large $c_\sigma$ comes from the endpoint $w=\delta$. 

Integrating by parts yields
\begin{equation}
\begin{split}
    \int_\delta^\infty g(w)\cos(\sqrt{c_\sigma}w-\tfrac{3\pi}{4})\,d w
&=-\frac{g(\delta)\sin(\delta\sqrt{c_\sigma}-\tfrac{3\pi}{4})}{\sqrt{c_\sigma}} 
\\
&-\frac{g'(\delta)\cos(\delta\sqrt{c_\sigma}-\tfrac{3\pi}{4})}{c_\sigma}+O(c_\sigma^{-3/2}),
\end{split}
\end{equation}
since all contributions at infinity vanish. Hence, $I_2(u,v)$ reduces at leading order in $c_\sigma$ to:
\begin{equation}
\begin{split}
I_2(u,v) & \underset{c_\sigma \gg 1}{\simeq} - u^{d/2-1} \frac{g(\delta)\,\sin\!\bigl(\sqrt{c_\sigma}\delta\,-\tfrac{3\pi}{4}\bigr)}{\sqrt{\pi}\;c_\sigma^{1/4}} \\
&\simeq \sqrt{\frac{2}{\pi}} \frac{1}{(\delta \sqrt{c_\sigma})^{1/2}} \left(\sqrt{\frac{u \log(v)}{v-1}}\frac{1}{\delta}\right)^{d-2}\cos(\delta \sqrt{c_\sigma} -\frac{\pi}{4}) .
\end{split}
\end{equation}
Thus we see that the $I_2$ term is suppressed both in inverse powers of $\delta \sqrt{c_\sigma}$ and positive powers of $\sqrt{\frac{u \log(v)}{v-1}}/\delta$.

\input{large_volume}

\bibliographystyle{ssg}
\bibliography{LargeCharge-bib}

\end{document}

%% file: large_volume.tex
\section{The large volume limit at fixed charge density}\label{app:large-volume}
We take the large volume limit of the two-point functions in the
ground state $|\mathcal Z^j\rangle$ of charge $j>0$. From their short distance
expansion we recover the leading large-$j/N$ terms in the products of
OPE coefficients for $\sigma$ and the even-spin singlet currents in
section~2.2. For scalar singlets of dimension $2n$ we determine the
sum of the products of OPE coefficients.

\subsection{Two-point functions on the cylinder}\label{sec:lv-cylinder}

We restore the radius $R$ of the sphere in section~3.1. Let
$\tau=\tau_3-\tau_4>0$ be the Euclidean time separation and $\theta$
the angle between the insertions. For $k=1,3$ we consider
\begin{equation}\label{eq:lv-observable}
 G_{kk}(x;R)=\langle\bar{\mathcal Z}^j|\phi_k(\tau,\theta)
              \phi_k(0,0)|\mathcal Z^j\rangle,\qquad
 x=(\tau,\vec x),\quad |\vec x|=R\theta,\quad r=|x| .
\end{equation}
There is no sum over $k$. The fields evolve with $H$ on the infinite
Euclidean time axis. For $2<d<4$ we use the vacuum normalization
of Eq.~\eqref{eq:HHLL} on $\mathbb R^d$,
\begin{equation}\label{eq:lv-unit}
 \langle\phi_k(x)\phi_l(0)\rangle_{\rm vac}
 =\frac{\delta_{kl}}{r^{2\Delta_\phi}},\qquad
 \Delta_\phi=\frac d2-1
\end{equation}
at leading order in $1/N$.

We first take $j,N\to\infty$ at fixed $\hat j=j/N$. To take the large
volume limit we use the charge density $q$ of Eq. \ref{eq:energy-charge-density},
\begin{equation}\label{eq:lv-density}
 q=\frac{j}{R^{d-1}},\qquad
 \frac{j}{\operatorname{Vol}(S_R^{d-1})}=\frac{q}{\Omega_{d-1}},\qquad
 \Omega_{d-1}=\frac{2\pi^{d/2}}{\Gamma(d/2)} .
\end{equation}
Since $j$ and $N$ are dimensionless, $q/N$ has mass dimension $d-1$.
We send $R/r$ to infinity at fixed $\tau$, $\vec x$ and $q r^{d-1}/N$.
Then $\theta\to0$ and $\hat j\to\infty$, so Eq.~\eqref{eq:jhat-to-csig} gives
\begin{equation}\label{eq:lv-jhat}
 \hat j=\left(\frac Rr\right)^{d-1}\frac{q r^{d-1}}{N}
 =\frac{d\,\Gamma(-d/2)}{2^d\Gamma(d/2)}
      c_\sigma^{(d-1)/2}\left[1+O(c_\sigma^{-1})\right].
\end{equation}
Thus the saddle value $c_\sigma$ on the unit cylinder grows as $R^2$. The mass of the
neutral fields equals the chemical potential on this saddle by
Eqs.~\eqref{eq:v-saddle1}--\eqref{eq:mass-sigma}. Restoring $R$ gives
\begin{equation}\label{eq:lv-mass}
 m_\sigma(R)=\mu(R)=\frac{\alpha}{R}
 =\sqrt{\frac{\Delta_\phi^2}{R^2}+\frac{c_\sigma}{R^2}}\, .
\end{equation}
The curvature term $\Delta_\phi^2/R^2$ vanishes as $R\to\infty$.
Dividing \eqref{eq:lv-jhat} by $R^{d-1}$ fixes the limiting chemical
potential $\mu$ at the prescribed density,
\begin{equation}\label{eq:lv-mu}
 \mu=\lim_{R\to\infty}\frac{\alpha}{R},\qquad
 \mu^2=\lim_{R\to\infty}\frac{c_\sigma}{R^2},\qquad
 \frac qN=-\frac{\Gamma(1-d/2)}{2^{d-1}\Gamma(d/2)}\,\mu^{d-1}.
\end{equation}

We denote the limiting correlators by $G_{kk}(x)$. The cross-ratios
and the Weyl factors in Eqs.~\eqref{eq:cylinder-correlator} and \eqref{eq:cylinder-cross-ratios} give
\begin{equation}\label{eq:lv-cross}
 v=e^{-2\tau/R},\qquad
 \frac{u}{\sqrt v}=2\cosh\frac{\tau}{R}-2\cos\theta,\qquad
 G_{kk}(x;R)=\frac{f_{kk}(u,v)}{(R^2 u/\sqrt v)^{\Delta_\phi}} .
\end{equation}

\paragraph{The charged contribution.}
Restoring the radius in Eq.~(\hyperlink{equation.3.7}{3.7}) and using
$j=qR^{d-1}$ and $\alpha/R\to\mu$, we obtain
\begin{equation}\label{eq:lv-11-cylinder}
 G_{11}(x;R)=\frac{\Delta_\phi j}{\alpha R^{d-2}}
       \cosh\left(\frac{\alpha\tau}{R}\right)+O(1)
 \ \longrightarrow\
 \frac{\Delta_\phi q}{\mu}\cosh(\mu\tau)+O(1).
\end{equation}
Eliminating $q$ using \eqref{eq:lv-mu}, we find
\begin{equation}\label{eq:lv-11}
 G_{11}(x)=\frac{N\Gamma(2-d/2)}{2^{d-1}\Gamma(d/2)}
            \,\mu^{d-2}\cosh(\mu\tau)+O(1).
\end{equation}

\paragraph{The neutral contribution.}
The Green's function $G_\phi$ in Eq.~\eqref{eq:KG-for-Greens-function} has a unit source.
To recover the normalization of \eqref{eq:lv-unit} we use Eq.~\eqref{eq:Green-function-cylinder},
\begin{equation}\label{eq:lv-canonical}
 G_{33}(x;R)=\frac{G_\phi(x,0)}{C_\phi}+O(N^{-1}),\qquad
 C_\phi=\frac{1}{(d-2)\Omega_{d-1}}
       =\frac{\Gamma(\Delta_\phi)}{4\pi^{d/2}} .
\end{equation}
At fixed geodesic distance $s$ from the second insertion the metric tends to
\begin{equation}\label{eq:lv-metric}
 d\tau^2+ds^2+R^2\sin^2(s/R)d\Omega_{d-2}^2
 \ \longrightarrow\ d\tau^2+ds^2+s^2d\Omega_{d-2}^2 .
\end{equation}
On any fixed ball the Laplacian and the delta function in Eq.~\eqref{eq:KG-for-Greens-function}
approach their flat space limits. By \eqref{eq:lv-mass} the limiting
Green's function satisfies
\begin{equation}\label{eq:lv-green}
 (-\partial^2+\mu^2)G_\phi(x,0)=\delta^{(d)}(x),\qquad
 G_\phi(x,0)\longrightarrow 0\quad (r\to\infty).
\end{equation}
Let $p$ be the Euclidean momentum conjugate to $x$. Fourier transformation
and the Schwinger representation with parameter $t$ give
\begin{equation}\label{eq:lv-fourier}
 G_\phi(x,0)=\int\frac{d^dp}{(2\pi)^d}\frac{e^{ip\cdot x}}{p^2+\mu^2}
 =\int_0^\infty\frac{dt}{(4\pi t)^{d/2}}\,e^{-\mu^2t-r^2/(4t)} .
\end{equation}
Evaluating the integral in terms of the modified Bessel function gives
\begin{equation}\label{eq:lv-33}
 G_{33}(x)=\frac{2^{1-\Delta_\phi}}{\Gamma(\Delta_\phi)}
        \left(\frac{\mu}{r}\right)^{\Delta_\phi}
        K_{\Delta_\phi}(\mu r)+O(N^{-1}) .
\end{equation}
Both $\mu r$ and $\mu\tau$ are dimensionless. Denoting mass dimensions by
brackets, we have
\begin{equation}\label{eq:lv-units}
 \begin{gathered}
 [R]=[r]=[\tau]=-1,\qquad [q]=d-1,\qquad [\mu]=1,\\
 [q/\mu]=[\mu^{d-2}]=[G_{11}]=[G_{33}]=d-2=2\Delta_\phi .
 \end{gathered}
\end{equation}
For $d=3$ we obtain
\begin{equation}\label{eq:lv-three}
 G_{11}(x)=\frac{N\mu}{2}\cosh(\mu\tau)+O(1),\quad
 G_{33}(x)=\frac{e^{-\mu r}}{r}+O(N^{-1}),\quad
 \mu^2=\frac{q}{N} .
\end{equation}

\subsection{The saddle point at fixed charge density}\label{sec:lv-saddle}

We now derive both two-point functions directly on $\mathbb R^d$.
We introduce $\mu$ as a Lagrange multiplier for the prescribed charge
per unit volume $q/\Omega_{d-1}$. In terms of the unit-normalized
fields in \eqref{eq:lv-unit}, the canonically normalized complex field
of charge one in Eq.~\eqref{eq:action-cylinder-chem-pot} is
\begin{equation}\label{eq:lv-complex}
 \mathcal Z=\sqrt{\frac{C_\phi}{2}}\,(\phi_1+i\phi_2),\qquad
 [Q,\mathcal Z]=\mathcal Z .
\end{equation}
With this normalization the neutral part of the action is
\begin{equation}\label{eq:lv-neutral-action}
 S_{\rm neutral}=\frac{C_\phi}{2}\sum_{a=3}^N
 \int d^dx\,\phi_a(x)(-\partial^2+\sigma)\phi_a(x).
\end{equation}
For a constant charged field $\mathcal Z_{\rm cl}$ the shifted derivatives
in \eqref{eq:action-cylinder-chem-pot} give $-\mu^2|\mathcal Z_{\rm cl}|^2$. Integrating out each
neutral field at constant $\sigma$ gives $\tfrac12\log(1+\sigma/p^2)$
per momentum mode after vacuum subtraction. To leading order in $N$ the
effective potential is (see Eq.~(2.8) of~\cite{Dondi:2024vua})
\begin{equation}\label{eq:lv-potential}
 V=(\sigma-\mu^2)|\mathcal Z_{\rm cl}|^2+
 \frac N2\int\frac{d^dp}{(2\pi)^d}
 \left[\log\left(1+\frac{\sigma}{p^2}\right)-\frac{\sigma}{p^2}\right].
\end{equation}
The linear counterterm fixes the zero density saddle at $\sigma=0$.

At fixed $q$ we extremize $V+\mu q/\Omega_{d-1}$ (see App.~A of~\cite{Dondi:2024vua}).
The equations for $\mu$ and $\bar{\mathcal Z}_{\rm cl}$ are
\begin{equation}\label{eq:lv-constraint}
 \frac{q}{\Omega_{d-1}}=2\mu|\mathcal Z_{\rm cl}|^2,\qquad
 (\sigma-\mu^2)\mathcal Z_{\rm cl}=0 .
\end{equation}
For $q>0$ the first equation requires $\mathcal Z_{\rm cl}\ne0$ and the
second fixes $\sigma_*=\mu^2$. Substituting in $\partial_\sigma V=0$ gives
\begin{equation}\label{eq:lv-gap}
 \frac{q}{N\Omega_{d-1}}
 =\mu\int\frac{d^dp}{(2\pi)^d}
 \left(\frac{1}{p^2}-\frac{1}{p^2+\mu^2}\right)
 =-\frac{\Gamma(1-d/2)}{(4\pi)^{d/2}}\,\mu^{d-1},
\end{equation}
which reproduces \eqref{eq:lv-mu} upon multiplication by $\Omega_{d-1}$.

\paragraph{The neutral contribution.}
Since $[Q,\phi_3]=0$, evolution with $H-\mu Q$ and with $H$ gives
the same two-point function. Inverting the quadratic operator
in \eqref{eq:lv-neutral-action} at $\sigma_*=\mu^2$ gives
\begin{equation}\label{eq:lv-flat-33}
 \begin{aligned}
 G_{33}(x)&=\frac{1}{C_\phi}\int\frac{d^dp}{(2\pi)^d}
       \frac{e^{ip\cdot x}}{p^2+\mu^2}+O(N^{-1})\\
 &=\frac{2^{1-\Delta_\phi}}{\Gamma(\Delta_\phi)}
        \left(\frac{\mu}{r}\right)^{\Delta_\phi}
        K_{\Delta_\phi}(\mu r)+O(N^{-1}),
 \end{aligned}
\end{equation}
where we used \eqref{eq:lv-fourier}. This agrees with \eqref{eq:lv-33}.

\paragraph{The charged contribution.}
The saddle is time independent for evolution with $H-\mu Q$.
For evolution with $H$ we use $[H,Q]=0$ and \eqref{eq:lv-complex},
\begin{equation}\label{eq:lv-time}
 e^{\tau H}\mathcal Z e^{-\tau H}
 =e^{\mu\tau}e^{\tau(H-\mu Q)}\mathcal Z e^{-\tau(H-\mu Q)} .
\end{equation}
For $\bar{\mathcal Z}$ the exponential is $e^{-\mu\tau}$. In the product of
two $\phi_1$ fields only the terms of total charge zero contribute.
Writing $\langle\,\cdot\,\rangle_q$ for the expectation value in the
ground state at fixed density, we have
\begin{equation}\label{eq:lv-pairs}
 G_{11}(x)=\frac{\langle\mathcal Z(x)\bar{\mathcal Z}(0)\rangle_q
         +\langle\bar{\mathcal Z}(x)\mathcal Z(0)\rangle_q}{2C_\phi}.
\end{equation}
The phase of $\mathcal Z_{\rm cl}$ cancels in each term. At the saddle,
\eqref{eq:lv-time}, \eqref{eq:lv-constraint} and \eqref{eq:lv-gap} give
\begin{equation}\label{eq:lv-orderings}
 \begin{aligned}
 G_{11}(x)&=\frac{|\mathcal Z_{\rm cl}|^2}{2C_\phi}
 \left(e^{\mu\tau}+e^{-\mu\tau}\right)+O(1)\\
 &=\frac{N\Gamma(2-d/2)}{2^{d-1}\Gamma(d/2)}
     \,\mu^{d-2}\cosh(\mu\tau)+O(1),
 \end{aligned}
\end{equation}
in agreement with \eqref{eq:lv-11}.

\subsection{Leading-twist singlet OPE coefficients at large \texorpdfstring{$\hat j$}{j hat}}\label{sec:lv-singlet}

We check the leading large-$\hat j$ terms in the products of OPE
coefficients in Eqs.~\eqref{eq:sigmaOPE}--\eqref{eq:higher-spin-OPE}. The operators are
$\sigma$ of twist two and the currents $\mathcal J_S^{(\ell)}$ of twist
$d-2$ and even spin $\ell\geq2$.

Using \eqref{eq:lv-cross} in the singlet projection \eqref{eq:HHLL-singlet} gives
\begin{equation}\label{eq:lv-singlet}
 G_S(x)=\frac{2}{N}G_{11}(x)+\frac{N-2}{N}G_{33}(x),\qquad
 \lim_{R\to\infty} f_S(u,v)=r^{d-2}G_S(x).
\end{equation}
Here $G_{22}=G_{11}$ and the $N-2$ neutral correlators are equal.
Both terms contribute at order one. We work to this order below. At
$d=3$ we find
\begin{equation}\label{eq:lv-3ope}
 \begin{aligned}
 rG_S(x)&=e^{-\mu r}+\mu r\cosh(\mu\tau)\\
 &=1+\frac{\mu^2 r^2}{2}
   +\frac{\mu^3 r}{2}\left(\tau^2-\frac{r^2}{3}\right)
   +O\big((\mu r)^4\big) .
 \end{aligned}
\end{equation}
The terms linear in $\mu r$ cancel. The quadratic term is due to $\sigma$
and the traceless combination at cubic order to the stress tensor.

For general $d$ the two series in \eqref{eq:lv-33} start at $r^{2-d}$ and
$r^0$. The constant term in $G_{33}$ is the negative of that in
$2G_{11}/N$ by \eqref{eq:lv-11},
\begin{equation}\label{eq:lv-cancellation}
 \frac{\Gamma(1-d/2)}{\Gamma(d/2-1)}
 \left(\frac{\mu}{2}\right)^{d-2}
 =-\frac{\Gamma(2-d/2)}{\Gamma(d/2)}
 \left(\frac{\mu}{2}\right)^{d-2} .
\end{equation}
Expanding at $\mu r\ll1$ and fixed $\tau/r$ gives
\begin{equation}\label{eq:lv-series}
 \begin{aligned}
 r^{d-2}G_S(x)={}&1+\frac{(\mu r)^2}{2(4-d)}+O\big((\mu r)^4\big)\\
 &+\frac{\Gamma(2-d/2)}{\Gamma(d/2)}\left(\frac{\mu r}{2}\right)^{d-2}
 \left[\cosh(\mu\tau)-1-\frac{(\mu r)^2}{2d}
 +O((\mu r)^4)\right].
 \end{aligned}
\end{equation}
For a primary of dimension $\Delta$ and spin $\ell$, the highest power of
$\tau/r$ follows from Eqs.~\eqref{eq:lightcone-expansion} and \eqref{eq:lightcone-block}. Since $R^2u\to r^2$
and $R(1-v)/2\to\tau$, the leading term of the lightcone block gives
\begin{equation}\label{eq:lv-block}
 R^\Delta u^{(\Delta-\ell)/2}\left(\frac{1-v}{2}\right)^\ell
 \ \longrightarrow\ r^{\Delta-\ell}\tau^\ell .
\end{equation}
Traces lower the angular degree and translation invariance sets the
one-point functions of descendants to zero. For the currents
$\mathcal J_S^{(\ell)}$ of dimension $d-2+\ell$, only $\cosh(\mu\tau)$
contributes to $r^{d-2}\tau^\ell$ in \eqref{eq:lv-series}. Matching this term and $r^2$ gives
\begin{align}
 \lim_{R\to\infty}
 \frac{\lambda_{\bar{\mathcal Z}^j\mathcal Z^j\sigma}\lambda_{\phi_3\phi_3\sigma}}{R^2}
 &=\frac{\mu^2}{2(4-d)},\label{eq:lv-sigma}\\
 \lim_{R\to\infty}
 \frac{\lambda_{\bar{\mathcal Z}^j\mathcal Z^j\mathcal J_S^{(\ell)}}
 \lambda_{\phi_3\phi_3\mathcal J_S^{(\ell)}}}{R^{d-2+\ell}}
 &=\frac{2^{2-d}\Gamma(2-d/2)}{\ell!\,\Gamma(d/2)}\mu^{d-2+\ell},
 \label{eq:lv-currents}
\end{align}
for even $\ell\geq2$. Since
$c_\sigma/R^2\to\mu^2$, these are precisely the leading terms at large
$c_\sigma$ in Eqs.~\eqref{eq:sigmaOPE}--\eqref{eq:higher-spin-OPE}.

\subsection{Scalar OPE coefficients}\label{sec:lv-scalars}

To isolate the scalar primaries, we average over the direction $\hat x$ of
the Euclidean separation at fixed $r$. We use the time-ordered correlator,
which is even in $\tau$, and define
\begin{equation}\label{eq:lv-average}
 \overline G_S(r)=\frac{1}{\Omega_{d-1}}
             \int_{S^{d-1}}d\Omega_{\hat x}\,G_S(r\hat x).
\end{equation}
For nonzero even spin the angular integral contracts the indices of
the operator in pairs and hence vanishes by tracelessness. For instance,
at $d=3$ we can perform the integral in \eqref{eq:lv-3ope} directly.
Setting $\eta=\tau/r$ we find
\begin{equation}\label{eq:lv-average-three}
 r\overline G_S(r)=e^{-\mu r}+\frac{\mu r}{2}
    \int_{-1}^1d\eta\,\cosh(\mu r\eta)
    =e^{-\mu r}+\sinh(\mu r)=\cosh(\mu r) .
\end{equation}

For general $d$, both $G_\phi$ and $\cosh(\mu\tau)$ satisfy the massive
field equation away from the origin. The angular part of the Laplacian
integrates to zero, leaving
\begin{equation}\label{eq:lv-radial}
 \left(\frac{d^2}{dr^2}+\frac{d-1}{r}\frac{d}{dr}-\mu^2\right)
     \overline G_S(r)=0,\qquad r>0 .
\end{equation}
Suppose the leading power at small $r$ is $r^\nu$. The mass term in
\eqref{eq:lv-radial} is of order $r^\nu$, so the coefficient of
$r^{\nu-2}$ from the Laplacian must vanish,
\begin{equation}\label{eq:lv-powers}
 \partial^2 r^\nu=\nu(\nu+d-2)r^{\nu-2},\qquad \nu(\nu+d-2)=0 .
\end{equation}
The two solutions start with $r^{2-d}$ and a constant, respectively.
The constant terms in $G_S$ cancel by \eqref{eq:lv-cancellation}, so
the solution starting with a constant is absent.

In the vacuum only the identity has a nonzero one-point function.
Equation~\eqref{eq:lv-unit} therefore fixes its coefficient in the
light-light OPE. Taking the singlet projection gives
\begin{equation}\label{eq:lv-identity}
 \phi_k(x)\phi_l(0)=\frac{\delta_{kl}}{r^{d-2}}\,\mathbf 1+\ldots,\qquad
 \frac1N\sum_{k=1}^N\phi_k(x)\phi_k(0)=\frac{\mathbf 1}{r^{d-2}}+\ldots .
\end{equation}
Since $\langle\mathbf 1\rangle_q=1$ and the identity term is independent
of the direction of $x$, we have
\begin{equation}\label{eq:lv-boundary}
 \lim_{r\to0}r^{d-2}\overline G_S(r)=1 .
\end{equation}

The Laplacian lowers the power of $r$ by two. To cancel the mass term
in \eqref{eq:lv-radial} at each order we therefore write
\begin{equation}\label{eq:lv-expansion}
 \overline G_S(r)=r^{2-d}\sum_{n=0}^\infty b_n(\mu r)^{2n},
 \qquad b_0=1 .
\end{equation}
For the term with index $n$ we use
\begin{equation}\label{eq:lv-laplacian}
 \partial^2 r^{2-d+2n}=2n(2n+2-d)\,r^{2-d+2(n-1)} .
\end{equation}
The Laplacian acting on the term with coefficient $b_n$ gives the same
power of $r$ as the mass term acting on the term with coefficient
$b_{n-1}$. Equating coefficients of $\mu^{2n}r^{2-d+2(n-1)}$ in
\eqref{eq:lv-radial} gives
\begin{equation}\label{eq:lv-rec}
 2n(2n+2-d)b_n=b_{n-1},\qquad n\geq1 .
\end{equation}
Iterating from $b_0=1$ we obtain
\begin{equation}\label{eq:lv-bn}
 b_n=\prod_{k=1}^n\frac{1}{4k(k+1-d/2)}
     =\frac{\Gamma(2-d/2)}{4^n n!\,\Gamma(n+2-d/2)} .
\end{equation}
At $d=3$ this gives $b_n=1/(2n)!$ as in \eqref{eq:lv-average-three}.

For a unit-normalized scalar singlet $\mathcal O$ of dimension $\Delta$,
the state-operator correspondence gives its one-point function at fixed
charge density,
\begin{equation}\label{eq:lv-onepoint}
 \langle\mathcal O\rangle_q
   =\lim_{R\to\infty}
      \frac{\lambda_{\bar{\mathcal Z}^j\mathcal Z^j\mathcal O}}{R^\Delta}.
\end{equation}
As in section~2.2.3 we suppress the indices in $\lambda_{\phi\phi\mathcal O}$,
since the tensor structure is $\delta_{kl}$. The angular average of the
light-light OPE reads
\begin{equation}\label{eq:lv-scalar-ope}
 r^{d-2}\overline G_S(r)=1+
 \sum_{\substack{\mathcal O\,{\rm scalar\ singlet}\\\mathcal O\ne\mathbf 1}}
 r^\Delta\lambda_{\phi\phi\mathcal O}\langle\mathcal O\rangle_q .
\end{equation}
In the large volume limit, \eqref{eq:lv-mu} and \eqref{eq:lv-cross}
give the double scaling limit of Eq.~\eqref{eq:double-scale-u-csig},
\begin{equation}\label{eq:lv-scaling}
 R^2 u\longrightarrow r^2,\qquad
 \frac{c_\sigma}{R^2}\longrightarrow\mu^2,\qquad
 (u c_\sigma)^n\longrightarrow(\mu r)^{2n}.
\end{equation}
For a scalar singlet of leading large-$N$ dimension $\Delta=2n$,
we use \eqref{eq:lv-onepoint} and \eqref{eq:lv-scaling} to write its
contribution to \eqref{eq:lv-scalar-ope} as
\begin{equation}\label{eq:lv-term}
 r^{2n}\lambda_{\phi\phi\mathcal O}\langle\mathcal O\rangle_q
 =(\mu r)^{2n}\lim_{R\to\infty}
 \frac{\lambda_{\bar{\mathcal Z}^j\mathcal Z^j\mathcal O}
       \lambda_{\phi\phi\mathcal O}}{c_\sigma^n} .
\end{equation}
Summing over an orthonormal basis of scalar singlet primaries
$\mathcal O$ of dimension $2n$, we compare the coefficient of
$(\mu r)^{2n}$ with \eqref{eq:lv-expansion}. Using \eqref{eq:lv-bn},
we find for $n\geq1$
\begin{equation}\label{eq:lv-sum}
 \lim_{R\to\infty}
 \sum_{\Delta_{\mathcal O}=2n}
 \frac{\lambda_{\bar{\mathcal Z}^j\mathcal Z^j\mathcal O}
       \lambda_{\phi\phi\mathcal O}}{c_\sigma^n}
 =b_n=\frac{\Gamma(2-d/2)}{4^n n!\,\Gamma(n+2-d/2)} .
\end{equation}
$b_n$ agrees with the right hand side of
Eq.~\eqref{eq:higher-twist-cb-coeffs}. When several scalar singlets have the same leading
dimension $2n$, the angular average determines only the sum
in \eqref{eq:lv-sum}.